\documentclass[aps,pra,twocolumn,reprint,superscriptaddress,nofootinbib,longbibliography]{revtex4-2}
\usepackage{amsmath,amssymb,amsthm}
\usepackage{txfonts}
\usepackage{dsfont}
\usepackage{graphicx}
\usepackage{bm}
\usepackage{xcolor}
\usepackage{ragged2e}
\usepackage{placeins}
\usepackage[colorlinks=true,linkcolor=blue!60!black,citecolor=blue!60!black,urlcolor=blue!60!black]{hyperref}
\newtheorem{theorem}{Theorem}
\newtheorem{observation}{Observation}
\newtheorem{lemma}{Lemma}
\newtheorem{corollary}{Corollary}
\newcommand{\id}{\mathds{1}}
\newcommand{\tr}{\operatorname{Tr}}
\newcommand{\eff}{\mathrm{eff}}
\newcommand{\ket}[1]{|#1\rangle}
\newcommand{\bra}[1]{\langle #1|}

\begin{document}

\title{Classical shadows from untrusted devices}

\author{Sudip Chakrabarty}
\email{sudip27042000@gmail.com}
\affiliation{S. N. Bose National Centre for Basic Sciences, Block JD, Sector III, Salt Lake, Kolkata 700106, India}

\begin{abstract}
Classical shadows are compact records of random Pauli measurements, from which many properties of a many-qubit state can be predicted with a number of copies that grows only logarithmically with the number of properties. They have become a standard tool for reading out quantum processors, yet every shadow protocol rests on a hidden assumption, namely that the measuring device is trusted. This cannot be granted when a skeptical party has to be convinced, and what a shadow proves without it has not been determined. We show that an untrusted shadow is merely the record of a Bell experiment, so that classical devices fake the shadow test of multipartite entanglement for Greenberger-Horne-Zeilinger states of any size. The remedy must therefore change the experiment itself. Teleporting every share into self-tested measurement stations makes the record the honest shadow of the source after local operations and local transpositions, whatever the devices do. Every separability criterion, chosen after the data are taken, then becomes a device-independent entanglement test, with explicit robustness bounds for linear witnesses. A classical shadow can thus certify entanglement even when nothing about the measuring devices is trusted.
\end{abstract}

\maketitle

\section{Introduction}\label{sec:intro}

Learning the quantum state of an unknown system is expensive. A complete description of $n$ qubits involves $4^n-1$ real parameters, a number that grows exponentially with $n$, while every measurement returns only a few bits and destroys the copy on which it acts. Most experiments, however, need only some properties of the state, and classical shadows exploit this \cite{Huang2020,Aaronson2018,Elben2023}. Each copy is measured in a local Pauli basis chosen at random, the settings and outcomes are stored as a compact classical record known as the \emph{classical shadow}, and only afterwards does one decide which properties to predict. The number of copies grows merely logarithmically with the number of properties, and the same shadow data yield local observables and fidelities \cite{Huang2020,Huang2021}, entanglement witnesses and moments of the partial transpose \cite{Elben2020,Yu2021,Neven2021,ChakrabartyPT2026}, bounds on the quantum Fisher information \cite{Rath2021}, and moments of quasiprobability distributions that reveal nonclassicality and magic \cite{Mallick2025Wigner,ChakrabartyKD2026,ChakrabartyMHQ2026,ChakrabartyOpCert2026,Sharma2026Magic}. Shadows and related randomized measurements have been used to estimate fermionic observables in quantum chemistry \cite{Zhao2021,Huggins2022}, to compare devices across platforms \cite{Elben2020CP}, to learn quantum phases with classical machine learning \cite{HuangScience2022}, and to probe entanglement with trapped ions, photons and superconducting qubits \cite{Brydges2019,Struchalin2021,Zhang2021}. Their estimators can be improved with shallow random circuits \cite{Bertoni2024} and corrected for measurement noise of a known form \cite{Chen2021,Koh2022}.

However, all of this rests on a silent assumption, namely that the device measured in the basis it was told to use. For experimenters who build and calibrate their own apparatus this is natural. It cannot be granted when a skeptical party has to be convinced, for instance a client who reads out a remote processor, or a network node that receives entanglement from a third party it does not control. Device-independent (DI) protocols were designed for such situations and draw their conclusions from observed correlations alone \cite{Brunner2014,Acin2007,Supic2020}. They certify entanglement through Bell inequalities \cite{Bancal2011,Moroder2013}, and once the quantum inputs of measurement-device-independent witnesses \cite{Branciard2013,Buscemi2012, nlz1-h6qr} are self-tested in a network, they certify every entangled state \cite{Bowles2018PRL,Bowles2018PRA}. Self-tests also let a classical user command an untrusted quantum system \cite{Reichardt2013}, and they certify target states without assuming independent rounds \cite{Gocanin2022}, in networks \cite{Yang2014,Baccari2020,Supic2023,Sarkar2026} and approximately \cite{Pal2014}. Each of these protocols, however, answers a question fixed in advance or needs the full table of input-output probabilities, and none produces a short record that answers many questions chosen after the experiment. Even with trusted devices the meaning of a shadow record is subtle \cite{Karaiskos2025}, and what a shadow reveals when nothing about the measuring devices is trusted has remained unknown.

In this paper we ask whether a classical shadow can be taken with completely untrusted devices, and if so, which of its predictions survive. The answer decides whether shadows can serve as evidence outside the laboratory that produced them. It must also say precisely which properties remain certifiable, because a shadow is meant to answer questions that nobody fixed in advance.

We first show that the question is pressing. A device governed by local hidden variables (LHV) reproduces the shadow of a Bell pair and, for any number of qubits, a fidelity with the Greenberger-Horne-Zeilinger (GHZ) state that would certify genuine multipartite entanglement (GME). We then run the network of DI entanglement certification \cite{Bowles2018PRL,Bowles2018PRA,Supic2023} with uniformly random Pauli settings, so that every party teleports its share of the source into a station that is self-tested during the experiment. The data-taking is standard, but what such a record proves about the source had not been determined. Our central result, the reduction theorem, identifies the record of arbitrary devices with the honest shadow of the source after local channels and local transpositions. Every such processing can be realized, and for independent sources and devices without shared entanglement nothing else can occur. Consequently, separability criteria chosen after the experiment detect entanglement and suitable witnesses detect GME, robustly and for devices with memory, while a sound test can confirm only properties that local operations with shared randomness cannot create.

\section{Shadows are Bell experiments}\label{sec:bell}

We begin with the shadow protocol as it is used with trusted devices, and then look at the same data without trust. In the protocol of Ref.~\cite{Huang2020}, party $i$ draws a setting $x_i\in\{X,Y,Z\}$ uniformly at random, measures the projectors
\begin{align}
P_{b|x}=\tfrac12\big(\id+(-1)^b\sigma_x\big),\qquad b\in\{0,1\},
\label{eq:proj}
\end{align}
and stores the pair $(x_i,b_i)$. One round of the experiment defines the snapshot
\begin{align}
\hat\rho=\bigotimes_{i=1}^n\big(3P_{b_i|x_i}-\id\big),
\label{eq:snapshot}
\end{align}
whose average is the state itself. An observable $W=\sum_{\bm P}w_{\bm P}\bm P$, expanded in Pauli strings $\bm P=P_1\otimes\cdots\otimes P_n$, is thus estimated by $\sum_{\bm P}w_{\bm P}\langle\bm P\rangle$, where $\langle\bm P\rangle$ is the average product of the signs $(-1)^{b_i}$ in the rounds whose settings match $\bm P$ on its support.

\begin{figure*}[t]
\centering
\includegraphics[width=0.88\textwidth]{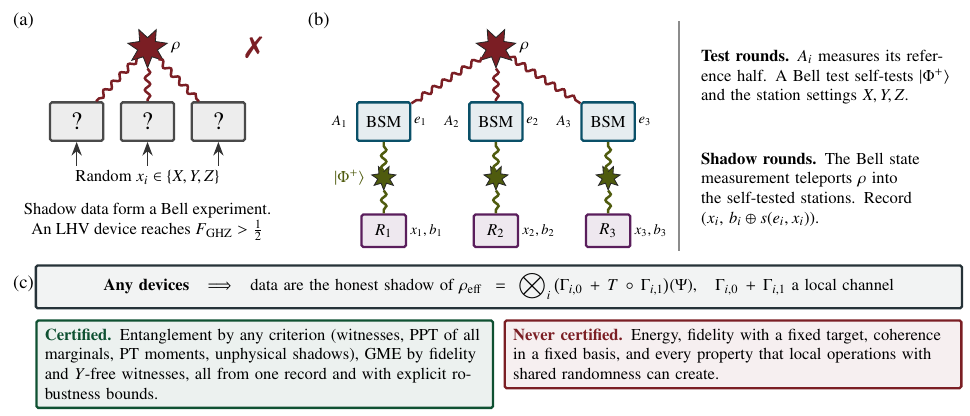}
\caption{\justifying\small Shadows with untrusted devices. (a) Naive shadows form a Bell experiment, and the classical strategy of Observation~\ref{obs:lhv} fakes GME. (b) DI shadows. The source $\rho$ (dark red star) is shared by devices $A_i$ (dark cyan boxes), each holding half of a reference pair (olive stars) whose other half is measured by a station $R_i$ (plum boxes) with random setting $x_i$. Shadow and test rounds are described on the right. (c) The reduction theorem, with certifiable properties (dark green box) and properties that can never be certified (dark red box).}
\label{fig:scheme}
\end{figure*}

Seen without trust, however, the record is merely the inputs and outputs of $n$ boxes with three inputs and two outputs each, as sketched in Fig.~\ref{fig:scheme}(a). Every shadow prediction is therefore a linear function of the observed behavior, that is, a Bell expression \cite{Brunner2014}, and any model that reproduces the behavior reproduces the prediction. A natural test case is the fidelity with the GHZ state $\ket{\rm GHZ}=(\ket{0}^{\otimes n}+\ket{1}^{\otimes n})/\sqrt2$, whose Pauli expansion consists of the even strings of $Z$ and the real part of $\bigotimes_j(X_j+iY_j)$ \cite{Mermin1990}. Replacing every Pauli operator by a predetermined sign and maximizing over the signs gives the following statement, proven in Appendix~\ref{sm:lhv}.

\begin{observation}\label{obs:lhv}
For the $n$-qubit GHZ state the largest shadow fidelity that an LHV device can produce is
\begin{align}
F_{\rm LHV}(n)=\frac12+2^{\lfloor n/2\rfloor-n},
\label{eq:FLHV}
\end{align}
which exceeds the GME threshold $1/2$ \cite{Bourennane2004} for every $n$. For $n=2$ an LHV device reproduces the complete shadow of the Bell state $\ket{\Phi^+}=(\ket{00}+\ket{11})/\sqrt2$.
\end{observation}

Figure~\ref{fig:thresholds}(a) shows the faked fidelity. LHV mimicry of shadow estimators was noted in Ref.~\cite{Cortes2026}, and Observation~\ref{obs:lhv} shows how far it reaches. The excess $2^{-\lceil n/2\rceil}$ shrinks with $n$, so the fake concerns certificates near the threshold, but without trust the threshold $1/2$ loses its meaning, and exceeding $F_{\rm LHV}$ certifies only nonlocality, see Appendix~\ref{sm:lhv}. No estimator can expose data with a classical explanation, so the remedy has to change the experiment itself.

\section{Device-independent shadows}\label{sec:di}

To prevent such cheating, the Pauli measurement must be given to a station whose behavior is checked during the experiment, as sketched in Fig.~\ref{fig:scheme}(b). Party $i$ operates a lab $L_i$ with a device $A_i$ and a station $R_i$, which share a reference pair, ideally $\ket{\Phi^+}$, while the source sends its unknown state to the devices. In every round the station draws a setting $x_i\in\{X,Y,Z\}$ and records an outcome $b_i$, whereas a trusted random bit, drawn by the user independently of all devices and hidden from the station, tells the device whether the round is a test round or a shadow round. In test rounds $A_i$ measures its reference half with one of six settings, and the data enter three Clauser-Horne-Shimony-Holt (CHSH) expressions \cite{CHSH1969}, one per pair of station settings. Their joint maximal violation self-tests the reference pair and the station observables $X$, $Y$ and $Z$, up to local isometries and a complex conjugation that may differ from lab to lab \cite{Acin2016,Bowles2018PRA,Supic2020}. In shadow rounds $A_i$ performs a Bell state measurement on its share of the source and its reference half, and announces the outcome $e_i\in\{0,1,2,3\}$, which labels $\sigma_0=\id$, $\sigma_1=X$, $\sigma_2=Y$ and $\sigma_3=Z$.

With honest devices a shadow round is quantum teleportation \cite{Bennett1993}, which moves the qubit of the source into the station up to the known Pauli operator $\sigma_e$. For a single party
\begin{align}
p(e,b\,|\,x)=\frac14\tr\!\big(\sigma_e\rho\,\sigma_e P_{b|x}\big)=\frac14\tr\!\big(\rho\,P_{b'|x}\big),
\label{eq:teleport}
\end{align}
where $b'=b\oplus s(e,x)$, and $s(e,x)=1$ exactly when $\sigma_e$ anticommutes with $\sigma_x$. The corrected pairs $(x_i,b_i')$ thus form an ordinary shadow of the source. Discarding failed Bell state measurements would open a loophole, and keeping them with a random correction depolarizes the qubit, so deterministic measurements, as with trapped ions and neutral atoms, are preferable.

We adopt the standard assumptions of DI protocols. Quantum theory holds, the settings and round types are random and independent of the devices, and no two parties communicate during a round, including the station and the device of the same lab. The setting $x_i$ stays unknown to every device until $e_i$ is announced, and the station learns neither the round type nor $e_i$ before it outputs $b_i$, as guaranteed by spacelike separation. An $n$-party DI shadow is thus a loophole-free Bell network of $2n$ nodes with heralded reference pairs. Since the station cannot tell the two kinds of rounds apart, its reduced state is the same in test and shadow rounds. The self-test therefore certifies the very measurement that produces the shadow. The source is prepared independently of the devices, and devices of different labs may share randomness but no entanglement, since shared entanglement could replace the source. Under these assumptions the joint state $\Psi$ defined below is separable across the labs exactly when the source is, and without them all statements below hold for the entanglement of the labs, the usual object of DI certification.

\section{Reduction theorem}\label{sec:reduction}

The self-test fixes how the stations measure, but not what the devices do between the source and the stations. To see what an adversarial device can do, note that after a local isometry a station that reaches the maximal CHSH values measures $X$ and $Z$ on a qubit $Q_i$, while its $Y$ measurement acts as $Y\otimes(\ket0\bra0-\ket1\bra1)$ on $Q_i$ and a hidden flag qubit $F_i$ \cite{Bowles2018PRA}, where $Q_i$ and $F_i$ belong to station $i$. The flag records whether the station effectively measures $Y$ or $-Y$, and as $Y^T=-Y$ while $X^T=X$ and $Z^T=Z$, flag value $1$ amounts to measuring the transposed projectors $P_{b|x}^{T}$. Let $E^{(i)}_{e}$ be the arbitrary measurement of device $A_i$ in shadow rounds, acting on all systems of $L_i$ except $Q_i$ and $F_i$, and let $\Psi$ be the joint state of all labs, including the source, every memory and all shared randomness. For $f\in\{0,1\}$ we define the local maps
\begin{align}
\Gamma_{i,f}(\Omega)=\sum_{e}\sigma_e\tr_{L_i\setminus Q_i}\!\Big[\big(E^{(i)}_e\otimes\ket f\bra f_{F_i}\big)\Omega\Big]\sigma_e ,
\label{eq:Gamma}
\end{align}
which keep the state that the device leaves on $Q_i$ for flag value $f$ and undo the announced Pauli operator. Each $\Gamma_{i,f}$ is completely positive, and $\Gamma_{i,0}+\Gamma_{i,1}$ is a quantum channel. With $T$ the transpose, any adversary is captured by the following theorem, which we call the reduction theorem and prove step by step in Appendix~\ref{em:reduction}.

\begin{theorem}\label{thm:reduction}
For any source, any devices and any stations that reach the maximal CHSH values, the corrected record is distributed exactly as the local Pauli shadow of the effective state
\begin{align}
\rho_\eff=\bigotimes_{i=1}^n\big(\Gamma_{i,0}+T\circ\Gamma_{i,1}\big)(\Psi).
\label{eq:rhoeff}
\end{align}
This holds conditionally on every string of settings, and hence for any setting distribution. Conversely, for any local channels $\Lambda_{i,f}$ and probabilities $p_{i,0}+p_{i,1}=1$, devices with ideal test statistics realize $\Gamma_{i,f}=p_{i,f}\Lambda_{i,f}$, as well as mixtures of such choices through shared randomness.
\end{theorem}

Under our assumptions the maps of Eq.~\eqref{eq:rhoeff} have exactly the form of the converse, as shown in Appendix~\ref{em:reduction}, so the theorem characterizes the record completely. Ref.~\cite{Bowles2018PRA} self-tests the Pauli observables up to the flag for witnesses fixed in advance, and Theorem~\ref{thm:reduction} adds the exact record of arbitrary devices, its converse and its completeness. The state $\Psi$ contains all shared randomness, so Eq.~\eqref{eq:rhoeff} describes local operations with shared randomness (LOSR) followed by local transpositions, in line with the LOSR ordering of semiquantum games \cite{Buscemi2012,Rosset2020,Schmid2020}, and for honest devices $\rho_\eff=\rho$. The map $T\circ\Gamma_{i,1}$ is not completely positive, so $\rho_\eff$ need not be a valid state although the record is a valid distribution, and each conclusion below rests on an explicitly stated property of the criterion used.

\begin{figure*}[t]
\centering
\includegraphics[width=\textwidth]{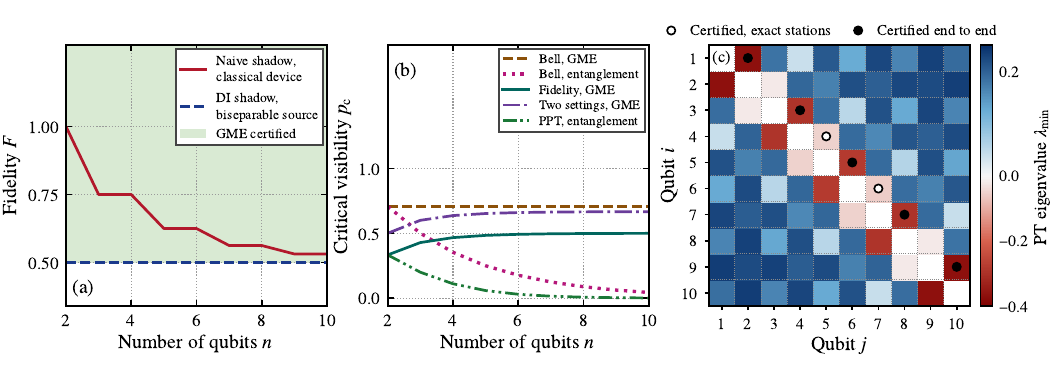}
\caption{\justifying\small GHZ states and a spin chain with untrusted devices. (a) Largest shadow fidelity $F$ of a classical (LHV) device in naive shadows (solid crimson), Eq.~\eqref{eq:FLHV}, and of biseparable sources in DI shadows with exact stations (dashed navy), Theorem~\ref{thm:gme}. (b) Critical visibility $p_{\rm c}$ of a noisy GHZ state with exact stations for the fidelity witness (solid teal), the two-setting stabilizer witness (dash-dotted purple) and the PPT test (dash-dot-dotted green), and for DI Bell-inequality witnesses of GME (dashed brown) and entanglement (dotted magenta). (c) DI entanglement map of the $n=10$ Heisenberg chain from $2\times10^5$ rounds, with the smallest partial transpose (PT) eigenvalue $\lambda_{\min}$ of each two-body marginal, estimated above the diagonal and exact below it. White (black) circles mark pairs certified with exact stations at $99\%$ confidence (end to end with $10^8$ test rounds at $98\%$ confidence).}
\label{fig:thresholds}
\end{figure*}

\section{What a device-independent shadow certifies}\label{sec:certifies}

The reduction theorem tells us what the record is, and we now ask what it proves. For stations that reach the maximal CHSH values we expand Eq.~\eqref{eq:rhoeff} over strings of flag values,
\begin{align}
\rho_\eff=\sum_{\bm f\in\{0,1\}^n}T_{\bm f}\big(\sigma_{\bm f}\big),\qquad
\sigma_{\bm f}=\bigotimes_{i=1}^n\Gamma_{i,f_i}(\Psi),
\label{eq:flags}
\end{align}
where $T_{\bm f}$ transposes the labs with $f_i=1$ and every $\sigma_{\bm f}$ is positive. A local transpose keeps products of positive operators positive and leaves traces unchanged, which gives our first consequence, proven in Appendix~\ref{em:gme}.

\begin{corollary}\label{cor:any}
If $\Psi$ is fully separable, then $\rho_\eff$ and all its marginals are fully separable states. Any entanglement criterion that is violated by $\rho_\eff$ or by one of its marginals therefore certifies device-independently that $\Psi$ is entangled.
\end{corollary}

The criterion may be the positive partial transpose (PPT) test on every two-body marginal \cite{Peres1996,Horodecki1996}, a moment criterion \cite{Elben2020,Yu2021,Neven2021,Mallick2025,Mukherjee2025}, or witnesses chosen after the experiment \cite{Guhne2009}. With finite data each criterion becomes a linear witness, chosen on one half of the record and evaluated on the other, and $M$ witnesses cost only a factor $\log M$ in rounds, as for trusted shadows \cite{Huang2020}.

Genuine multipartite entanglement requires more care, because a biseparable state may contain entangled blocks of several labs, and a transpose acting on part of such a block can produce negative eigenvalues. We therefore call a GME witness $W$ conjugation robust if $\tr(W^{T_S}\tau)\ge0$ for every biseparable state $\tau$ and every subset $S$ of labs, where $T_S$ is the partial transpose on $S$. Two widely used families of GME witnesses have this property, as stated next and proven in Appendix~\ref{em:gme}.

\begin{theorem}\label{thm:gme}
If $W$ is conjugation robust, then $\tr(W\rho_\eff)<0$ certifies device-independently that $\Psi$ is GME. Every fidelity witness $W_\psi=\alpha_\psi\id-\ket\psi\bra\psi$, with $\alpha_\psi$ the largest squared overlap (fidelity) of $\ket\psi$ with biseparable pure states, is conjugation robust, and so is every witness whose Pauli expansion contains no $Y$.
\end{theorem}

For GHZ states with white noise the fidelity witness thus tolerates as much noise as with trusted devices, whereas DI witnesses based on Bell inequalities need visibility $1/\sqrt2$ \cite{Svetlichny1987,Bancal2011}, and the stabilizer witness of Ref.~\cite{Toth2005}, which contains no $Y$, needs only two station settings, see Fig.~\ref{fig:thresholds}(b) and Appendix~\ref{sm:numerics}.

The converse part of Theorem~\ref{thm:reduction} also limits what can be learned. A test, any rule acting on the full record, is $\gamma$-sound for a set $\mathcal P$ of $n$-qubit source states if it accepts sources outside $\mathcal P$ with probability at most $\gamma$ for all devices that obey our assumptions, and complete on $\sigma$ if honest devices with source $\sigma$ make it accept with probability above $\gamma$. We write $\rho\to\sigma$ when an LOSR map, that is, a mixture of products of local channels, takes $\rho$ to $\sigma$.

\begin{theorem}\label{thm:nogo}
Let a DI shadow test be $\gamma$-sound for $\mathcal P$ and complete on $\sigma$. Then every source $\rho$ with $\rho\to\sigma$ belongs to $\mathcal P$. In particular, if some source lies outside $\mathcal P$, honest devices with any fully separable source make the test accept with probability at most $\gamma$.
\end{theorem}

Its proof, given in Appendix~\ref{em:nogo}, lets devices that receive $\rho$ apply the LOSR map and then behave honestly, which makes them indistinguishable from honest devices with source $\sigma$. Local unitaries are LOSR maps that can be undone, so a test that is sound and complete on a state $\sigma$ must accept every state that differs from $\sigma$ by local unitaries. Energies, fidelities with a fixed target and coherences in a fixed basis change under local unitaries, and no such test can therefore certify a bound on them that a locally rotated source violates. This agrees with self-tests, which identify states only up to local isometries.

\section{Robust certification}\label{sec:robust}

Real stations pass the self-test only approximately, and the resulting bias can be bounded without the isometries of self-testing. Let $R^{(i)}_a$ be the actual station observables. For one lab in a state $\varrho$ the expected corrected signs $(-1)^{b'}$ of the three settings form a vector $\bm u$, which for exact Pauli stations is the Bloch vector of the teleported qubit and lies in the unit ball \cite{Wehner2008}. Imperfect stations let a device push $\bm u$ out of the ball, but only as far as the station observables fail to anticommute, as proven in Appendix~\ref{sm:robustproof}.

\begin{lemma}\label{lem:ball}
For any state $\varrho$ of a single lab, 
\begin{align*}
   |\bm u|^2\le1+\eta_\varrho, \;\; \text{where} \;\; \eta_\varrho=\max_{a<b}\big[\tr\big(\varrho\{R_a,R_b\}^2\big)\big]^{1/2}. 
\end{align*}
\end{lemma}

The quantity $\eta_\varrho$ depends only on the reduced state of the station, which is the same in test and shadow rounds. A sum of squares decomposition of each CHSH expression, derived in Appendix~\ref{sm:selftest}, bounds it by the deficits $\varepsilon^{(i)}_{ab}=2\sqrt2-\mathcal B^{(i)}_{ab}$ of the three CHSH values of lab $i$. With $\eta_i$ the value of $\eta_\varrho$ for the state of that lab,
\begin{align}
\eta_i\le\kappa\max_{a<b}\sqrt{\varepsilon^{(i)}_{ab}},\qquad\kappa=\big(2+\sqrt2\big)2^{1/4}\approx4.06 .
\label{eq:kappa}
\end{align}
A witness for two labs is a nonnegative function of the Bloch vectors of product states, and these two facts give an end-to-end certificate for pairs, proven in Appendix~\ref{sm:robustproof}.

\begin{theorem}\label{thm:robust}
Let $W=w_0\id+\bm a\cdot\bm\sigma\otimes\id+\id\otimes\bm b\cdot\bm\sigma+\sum_{kl}C_{kl}\sigma_k\otimes\sigma_l$ satisfy $\tr(W\tau)\ge0$ for all separable states $\tau$ of labs $i$ and $j$. If the marginal of $\Psi$ on these labs is separable, the expected DI shadow estimate obeys
\begin{align}
\mathbb E\big[\hat W\big]\ge-\frac{\eta_i\|\bm a\|+\eta_j\|\bm b\|}{2}-\frac{\eta_i+\eta_j}{2}\,\|C\| ,
\label{eq:robust}
\end{align}
where $\|C\|$ is the largest singular value of the correlation matrix $C$.
\end{theorem}

An estimate below the bound \eqref{eq:robust} certifies entanglement of labs $i$ and $j$, and Appendix~\ref{sm:robustproof} extends it to witnesses acting on more labs and gives a station for which the $\sqrt{\varepsilon}$ scaling is attained. With references of visibility $v$, for example, the singlet witness $\id+XX+YY+ZZ$ remains certified end to end for $v>0.941$ in the limit of infinitely many test rounds.

GME witnesses involve entangled blocks of labs, where this argument fails, but for witnesses without $Y$ Jordan's lemma \cite{Masanes2006} gives a sharp end-to-end bound, and witnesses with $Y$ obey an isometric bound. All these bounds hold round by round and are concave in the CHSH deficits, so Freedman's martingale inequality \cite{Freedman1975} turns them into certificates for devices with memory, as explained in Appendix~\ref{em:beyond} together with a test against a simulated adversary.

\section{Entanglement map of a spin chain}\label{sec:chain}

We apply the protocol to the ground state of the Heisenberg chain $H=\sum_i\bm\sigma_i\cdot\bm\sigma_{i+1}$ with $n=10$ spins and open boundaries, mixed with $3\%$ white noise and measured through three-setting stations with references of visibility $v=0.98$ in $2\times10^5$ simulated rounds \cite{Code}. For each of the $45$ pairs, one half of the record selects a PPT witness and the other half evaluates it with $99\%$ global confidence \cite{Maurer2009}, see Appendix~\ref{sm:numerics}. In the map of Fig.~\ref{fig:thresholds}(c), which reveals the bond alternation induced by the open boundaries, seven bonds are certified assuming exact station observables, the five strong bonds survive the end-to-end bound \eqref{eq:robust}, and no other pair is declared entangled. The memory-robust certificates of Theorem~\ref{thm:memory} give the same five bonds end to end. Simulated complete experiments certify these bonds for all $v\ge0.98$ with $10^8$ test and $10^6$ shadow rounds, see Fig.~\ref{fig:numerics}(a). This visibility means CHSH values of $2.77$, above present loophole-free Bell experiments \cite{Hensen2015,Nadlinger2022,Zhang2022}.

Because one record answers many questions, it also replaces many dedicated DI experiments of the kind in Refs.~\cite{Bowles2018PRL,Branciard2013}. For a $14$-qubit ring it certifies all nearest-neighbor bonds while testing all $91$ pairs with $83$ times fewer shadow rounds and $13$ times fewer test rounds than one dedicated experiment per pair, see Fig.~\ref{fig:numerics}(b), and no false positive occurred in our simulations \cite{Code}.

\section{Conclusions}\label{sec:conclusions}

Classical shadows have become a standard way of reading out quantum hardware, yet without trust in the measuring devices a shadow is only the record of a Bell experiment, and classical boxes pass the usual shadow tests for GHZ entanglement of any size. With teleportation into self-tested stations, the reduction theorem shows that untrusted devices can do no more than process each share locally and transpose it, and Theorem~\ref{thm:nogo} shows that no sound test, however clever, certifies a property that local operations with shared randomness can create. Entanglement therefore survives the loss of trust, since every separability criterion and every conjugation robust GME witness, chosen after the data are taken, keeps its device-independent meaning, and linear witnesses keep it with explicit constants, which for pairs of labs and for witnesses without $Y$ hold without assuming independent rounds.

For a client who reads out a remote processor, or a node that receives entanglement from a third party, a shadow-based entanglement claim is thus device independent only when the measurement is checked, and with self-tested stations the same record that a trusted experiment collects becomes such a certificate. Since the corrected record has the form of a trusted one, existing shadow protocols can adopt these certificates by adding stations and test rounds, keeping their estimators.

The construction is not tied to Pauli measurements on qubits, and any shadow protocol whose measurements can be self-tested, for instance with qudits, follows the same logic. Loophole-free Bell tests with trapped ions and neutral atoms \cite{Nadlinger2022,Zhang2022} already combine heralded entanglement with deterministic Bell state measurements, so small networks of this kind could take the first classical shadows that require no trust in the measuring devices.

\vspace{5mm}

\noindent \textbf{Data and code availability.} All numerical data and figures are generated by a self-contained Jupyter notebook, publicly available at \url{https://github.com/sudipchakrabarty27042000/DI-classical-shadows} \cite{Code}.

\noindent \textbf{Use of AI tools.} The problem was conceived and the
principal results were obtained by the author. The large language model Claude (Anthropic) was used to assist with editing the prose, developing the numerical codes and preparing the figures.

\appendix

\section{Proof of Observation~\ref{obs:lhv}}\label{sm:lhv}

Observation~\ref{obs:lhv} says that boxes without any quantum resource can produce a shadow fidelity with the GHZ state above the threshold $1/2$. The proof has two parts. We first write the GHZ projector as a sum of Pauli strings, because a shadow estimates precisely these strings, and we then ask how large this sum can become when every Pauli measurement is replaced by an answer fixed in advance.

The single-qubit projectors and coherences of the computational basis are
\begin{align}
\ket0\bra0&=\tfrac12(\id+Z),&\ket1\bra1&=\tfrac12(\id-Z),\nonumber\\
\ket0\bra1&=\tfrac12(X+iY),&\ket1\bra0&=\tfrac12(X-iY),
\end{align}
and inserting them into $\ket{\rm GHZ}\bra{\rm GHZ}$ with $\ket{\rm GHZ}=(\ket{0}^{\otimes n}+\ket{1}^{\otimes n})/\sqrt2$ gives
\begin{align}
\ket{\rm GHZ}\bra{\rm GHZ}
&=\frac{1}{2}\Big(\ket0\bra0^{\otimes n}+\ket1\bra1^{\otimes n} 
+\ket0\bra1^{\otimes n}+\ket1\bra0^{\otimes n}\Big)\nonumber\\
&=\frac{1}{2^n}\sum_{|S|\ {\rm even}}Z_S+\frac{1}{2^n}\,{\rm Re}\bigotimes_{j=1}^n\big(X_j+iY_j\big),
\label{eq:s1}
\end{align}
where $Z_S$ is the product of $Z$ over the qubits in the subset $S$. The first line is the population of the two branches of the GHZ state and the second line its coherence. When the two products of $(\id\pm Z)/2$ are multiplied out, a string $Z_S$ appears in the first with the sign $+1$ and in the second with the sign $(-1)^{|S|}$, so that the strings with odd $|S|$ cancel and those with even $|S|$ appear twice. The two products in the coherence are complex conjugates of each other, so they add up to twice the real part of $\bigotimes_j(X_j+iY_j)/2^n$. A string in this product that contains $k$ factors $Y$ carries the factor $i^k$, and it survives in the real part only for even $k$, with the sign $(-1)^{k/2}$. The shadow estimate of the fidelity is therefore a fixed linear combination of the correlators of even $Z$ strings and of strings of $X$ and $Y$ with an even number of $Y$.

We now let classical boxes produce these correlators. An LHV model gives every round a hidden variable that fixes the answers of all boxes to all settings, and the observed statistics are an average of such deterministic assignments. The estimated fidelity is linear in the statistics, so an average can never exceed its largest term, and it is enough to consider deterministic boxes. In such a box party $j$ answers the settings $X$, $Y$ and $Z$ with fixed signs $x_j$, $y_j$ and $z_j$, every correlator becomes a product of these signs, and Eq.~\eqref{eq:s1} turns into
\begin{align}
F=\frac1{2^n}\sum_{|S|\ {\rm even}}\prod_{j\in S}z_j+\frac{1}{2^n}\,{\rm Re}\prod_{j=1}^n\big(x_j+iy_j\big).
\label{eq:s2}
\end{align}
The population term contains $2^{n-1}$ products of signs, one for each even subset, so it is at most $1/2$, and it reaches $1/2$ when every box answers $+1$ to $Z$. This part of the fidelity is easy to fake because it only asks the boxes to agree in one basis. The coherence term is the interesting one. Each factor $x_j+iy_j$ is one of the four numbers $\pm1\pm i$, and we write it as
\begin{align}
x_j+iy_j=\sqrt2\,e^{i\pi(2k_j+1)/4},\qquad k_j\in\{0,1,2,3\}.
\end{align}
The moduli multiply and the phases add, so with $K=\sum_jk_j$ the product is
\begin{align}
\prod_{j=1}^n\big(x_j+iy_j\big)=2^{n/2}\,e^{i\pi(n+2K)/4},
\end{align}
whose real part is $2^{n/2}\cos[\pi(n+2K)/4]$. The integer $K$ can take every value between $0$ and $3n$, so $n+2K$ runs through all integers of the same parity as $n$ between $n$ and $7n$, which covers every residue of this parity modulo $8$. For even $n$ we can choose $n+2K$ to be a multiple of $8$, and the cosine equals one. For odd $n$ the angle is an odd multiple of $\pi/4$, the cosine is at most $1/\sqrt2$, and this value is again attained. In both cases the largest real part is $2^{\lfloor n/2\rfloor}$. The population and the coherence depend on different signs, so both maxima are reached at the same time, and adding them gives $F_{\rm LHV}(n)=1/2+2^{\lfloor n/2\rfloor-n}$ of Eq.~\eqref{eq:FLHV}. An exhaustive search over all $8^n$ deterministic assignments confirms this value for $n\le6$ \cite{Code}.

The coherence term is a Bell expression of Mermin type \cite{Mermin1990}. Its LHV bound is $2^{\lfloor n/2\rfloor-n}$, whereas the GHZ state reaches $1/2$, and this explains both the excess of the classical fake over the GME threshold and the way it shrinks with $n$. An observed fidelity above $F_{\rm LHV}(n)$ therefore certifies Bell nonlocality. It does not certify GME, since biseparable quantum models can also violate Mermin-type inequalities, and excluding them requires larger values \cite{Svetlichny1987,Bancal2011}.

For $n=2$ the classical boxes can even reproduce the whole shadow. Let them share three uniformly random signs $s$, $t$ and $u$. The first box answers $X$, $Y$ and $Z$ with $s$, $t$ and $u$, and the second box with $s$, $-t$ and $u$. Every local average vanishes because each sign is uniformly random, and the correlators between different settings vanish because different signs are independent. The only nonzero correlators are $\langle XX\rangle=\mathbb E[s^2]=1$, $\langle YY\rangle=\mathbb E[-t^2]=-1$ and $\langle ZZ\rangle=\mathbb E[u^2]=1$, so the reconstructed state is
\begin{align}
\hat\rho=\frac14\big(\id+XX-YY+ZZ\big)=\ket{\Phi^+}\bra{\Phi^+}.
\label{eq:s3}
\end{align}
The reason for this failure is physical. A shadow asks every qubit only about the three Pauli axes, and along each of these axes the Bell state shows perfect correlation or anticorrelation, which shared random signs reproduce. A violation of a Bell inequality would need settings between these axes, and a shadow never uses them. This completes the proof.

\section{Proof of Theorem~\ref{thm:reduction}}\label{em:reduction}

The idea of the proof is simple. Once the self-test has fixed the station, everything an untrusted device does in a shadow round can be described by a quantum instrument. The instrument returns the announced outcome $e$ and leaves some unnormalized state on the station qubit. The teleportation correction then rotates this state back by $\sigma_e$, and the only freedom that the self-test leaves to the station, a hidden flag, turns its $Y$ measurement into $-Y$, which acts on the measured qubit as a transposition. We first carry this out for a single lab, dropping the index $i$, then combine the labs, and finally prove the converse and the completeness statements. The lab consists of the station qubit $Q$, the flag $F$ and all remaining systems $L'$, on which the device acts.

After the isometry fixed by the self-test the station measures $P_{b|x}\otimes\id_F$ for $x=X$ and $x=Z$, while for $x=Y$ it measures the eigenprojectors of $Y\otimes(\ket0\bra0-\ket1\bra1)_F$,
\begin{align}
\tilde P_{b|Y}=P_{b|Y}\otimes\ket0\bra0_F+P_{b\oplus1|Y}\otimes\ket1\bra1_F .
\label{eq:flagY}
\end{align}
The self-test cannot fix the flag because the reference state $\ket{\Phi^+}$ is real, so its statistics do not change when both the station and the device replace their observables by complex conjugate ones. Since $X$ and $Z$ are real and symmetric while $Y^T=-Y$, the transposed projectors are
\begin{align}
P_{b|Y}^T&=\tfrac12\big(\id-(-1)^bY\big)=P_{b\oplus1|Y},\nonumber\\
P_{b|x}^T&=P_{b|x}\ \ (x=X,Z),
\end{align}
and all three settings take the common form
\begin{align}
\tilde P_{b|x}=P_{b|x}\otimes\ket0\bra0_F+P_{b|x}^{T}\otimes\ket1\bra1_F .
\label{eq:Ptilde}
\end{align}
A station with flag value $1$ thus measures the transpose of the intended projector.

In a shadow round the device performs some measurement $\{E_e\}$ on $L'$. This measurement cannot depend on $x$, because the setting stays hidden from the device until $e$ has been announced. The Born rule together with Eq.~\eqref{eq:Ptilde} gives the joint probability
\begin{align}
p(e,b\,|\,x)&=\tr\!\big[\big(E_e\otimes\tilde P_{b|x}\big)\Psi\big]\nonumber\\
&=\tr\!\big(P_{b|x}G_{e,0}\big)+\tr\!\big(P_{b|x}^{T}G_{e,1}\big),
\label{eq:em1}
\end{align}
where
\begin{align}
G_{e,f}=\tr_{L'F}\big[\big(E_e\otimes\ket f\bra f_F\big)\Psi\big]
\end{align}
is the unnormalized state that remains on $Q$ when the device obtains $e$ and the flag has the value $f$. Its trace is the probability of this event, and it is a positive operator because $E_e\otimes\ket f\bra f_F$ is positive. For honest devices and an ideal Bell state measurement one finds $G_{e,0}=\sigma_e\rho\,\sigma_e/4$ and $G_{e,1}=0$, which is the familiar statement that teleportation delivers the input up to a known Pauli operator.

The user does not record $b$ but the corrected outcome $b'=b\oplus s(e,x)$. Because $\sigma_e\sigma_x\sigma_e=(-1)^{s(e,x)}\sigma_x$, the correction is a conjugation by $\sigma_e$,
\begin{align}
P_{b'\oplus s(e,x)|x}=\sigma_eP_{b'|x}\sigma_e .
\end{align}
The probability of recording $b'$ after the announcement $e$ is the probability of the raw outcome $b=b'\oplus s(e,x)$. In the term with flag value $0$ the cyclicity of the trace moves the two Pauli operators onto $G_{e,0}$. In the term with flag value $1$ we also use that every Pauli matrix obeys $\sigma_e^T=\pm\sigma_e$, so that the two signs cancel in $(\sigma_eP\sigma_e)^T=\sigma_eP^T\sigma_e$, and that a trace is invariant under transposition,
\begin{align}
\tr\big(P^T_{b'\oplus s(e,x)|x}G_{e,1}\big)&=\tr\big(\sigma_eP^T_{b'|x}\sigma_eG_{e,1}\big)\nonumber\\
&=\tr\big(P^T_{b'|x}\,\sigma_eG_{e,1}\sigma_e\big)\nonumber\\
&=\tr\big(P_{b'|x}\,(\sigma_eG_{e,1}\sigma_e)^T\big).
\end{align}
Summing over the announcements $e$ gives
\begin{align}
p(b'\,|\,x)=\sum_e\Big[\tr\!\big(P_{b'|x}\,\sigma_eG_{e,0}\sigma_e\big)+\tr\!\big(P_{b'|x}\,(\sigma_eG_{e,1}\sigma_e)^T\big)\Big].
\label{eq:em2a}
\end{align}
The maps of Eq.~\eqref{eq:Gamma} are exactly $\Gamma_f(\Psi)=\sum_e\sigma_eG_{e,f}\sigma_e$, so that
\begin{align}
p(b'\,|\,x)=\tr\!\Big(P_{b'|x}\big[\Gamma_0(\Psi)+T\circ\Gamma_1(\Psi)\big]\Big).
\label{eq:em2}
\end{align}
In words, the corrected record of one lab is the honest shadow of the state that the device's processing, followed by the teleportation correction, leaves on the station qubit, with the flagged part transposed. Each $\Gamma_f$ is completely positive, because it is a sum of the completely positive maps $\Omega\mapsto\tr_{L'F}[(E_e\otimes\ket f\bra f_F)\Omega]$, each followed by a unitary conjugation. Their sum preserves the trace, since
\begin{align}
\sum_f\tr\Gamma_f(\Psi)&=\sum_{e,f}\tr G_{e,f}\nonumber\\
&=\tr\Big[\Big(\sum_eE_e\otimes\sum_f\ket f\bra f_F\Big)\Psi\Big]=1 .
\end{align}

The extension to many labs needs no new idea, because operators of different labs act on different systems and commute. For a fixed string of settings $\bm x$ the probability of the corrected outcomes $\bm b'$ is
\begin{align}
p(\bm b'\,|\,\bm x)&=\sum_{\bm e}\tr\Big[\bigotimes_i\big(E^{(i)}_{e_i}\otimes\tilde P^{(i)}_{c_i|x_i}\big)\Psi\Big]\nonumber\\
&=\tr\!\Big[\Big(\bigotimes_iP_{b_i'|x_i}\Big)\rho_\eff\Big],
\label{eq:em2b}
\end{align}
where $c_i=b_i'\oplus s(e_i,x_i)$ is the uncorrected outcome of lab $i$. To see the second equality we expand every $\tilde P^{(i)}$ as in Eq.~\eqref{eq:Ptilde}, which produces one term for each string of flag values, and carry out in each lab the steps that led from Eq.~\eqref{eq:em1} to Eq.~\eqref{eq:em2}. These steps act on different tensor factors and do not interfere with each other, and collecting all terms gives $\rho_\eff$ of Eq.~\eqref{eq:rhoeff}. The identity holds for every string $\bm x$, and therefore for any distribution of the settings.

For the converse we build devices that realize any prescribed local maps. Let the references be ideal. Before the experiment station $R_i$ and device $A_i$ receive a common classical bit $f_i$, equal to $1$ with probability $p_{i,1}$, which may be correlated with the bits of other labs through shared randomness. For $f_i=0$ the station measures $X$, $Y$ and $Z$, and for $f_i=1$ it measures $X$, $-Y$ and $Z$, while the device complex conjugates its six test observables. Both choices give ideal test statistics, because $\ket{\Phi^+}$ is invariant under complex conjugation. In shadow rounds the device applies the channel $\Lambda_{i,f_i}$ to its share of the source and then performs an ideal Bell state measurement between the output and its reference half. By Eqs.~\eqref{eq:teleport} and \eqref{eq:Ptilde} the station then measures $P_{b|x}$ for $f_i=0$ and $P_{b|x}^T$ for $f_i=1$ on the teleported qubit, which realizes $\Gamma_{i,f}=p_{i,f}\Lambda_{i,f}$ and, through the shared randomness, mixtures of such choices.

It remains to show that under our assumptions nothing else can occur. Let the source $\rho$ be prepared independently of the devices, and let the devices share no entanglement, so that
\begin{align}
\Psi=\rho\otimes\sum_\lambda q_\lambda\bigotimes_i\omega_{i,\lambda},
\end{align}
where $\omega_{i,\lambda}$ is the state of all other systems of lab $i$, including the flag, and $\lambda$ is the shared randomness. The flag belongs to the station and is never touched by the device. Projecting it onto $\ket f$ therefore leaves the source untouched, and it splits $\omega_{i,\lambda}$ into the probability $p_{i,f|\lambda}=\tr(\ket f\bra f_{F_i}\,\omega_{i,\lambda})$ and a conditional state $\omega_{i,\lambda,f}$. Inserting this into Eq.~\eqref{eq:Gamma} gives $\Gamma_{i,f}=p_{i,f|\lambda}\Lambda_{i,f,\lambda}$ for every $\lambda$, with
\begin{align}
\Lambda_{i,f,\lambda}(\varrho)=\sum_e\sigma_e\,\tr_{L_i\setminus Q_i}\big[E^{(i)}_e\big(\varrho\otimes\omega_{i,\lambda,f}\big)\big]\,\sigma_e .
\end{align}
This map is a channel because $\sum_eE^{(i)}_e=\id$. Hence $\rho_\eff$ is a mixture over $\lambda$ of the maps of the converse applied to $\rho$. The converse and this observation together characterize the record completely, and this completes the proof.

\section{Proof of Corollary~\ref{cor:any} and Theorem~\ref{thm:gme}}\label{em:gme}

Both statements rest on the flag decomposition of Eq.~\eqref{eq:flags}. Every operator $\sigma_{\bm f}$ is obtained from $\Psi$ by completely positive maps that act within single labs, so it inherits every product structure of $\Psi$. The transpositions also act lab by lab. A transposition never destroys the positivity of a single-lab operator, and full separability therefore survives. Biseparability is more fragile. A biseparable state may contain an entangled block of several labs, and transposing only part of such a block can produce negative eigenvalues. This is why GME needs the additional notion of conjugation robustness.

We begin with Corollary~\ref{cor:any}. Let $\Psi=\sum_\lambda p_\lambda\bigotimes_i\omega_{i,\lambda}$ be fully separable across the labs. Since each $\Gamma_{i,f}$ acts within lab $i$,
\begin{align}
T_{\bm f}\big(\sigma_{\bm f}\big)=\sum_\lambda p_\lambda\bigotimes_i\Big[T^{f_i}\circ\Gamma_{i,f_i}\big(\omega_{i,\lambda}\big)\Big],
\end{align}
where $T^{1}=T$ and $T^0$ is the identity. Each $\Gamma_{i,f}(\omega_{i,\lambda})$ is positive, and its transpose has the same spectrum and is positive as well. Every $T_{\bm f}(\sigma_{\bm f})$, and hence $\rho_\eff$, is therefore a positive combination of product operators, that is, an unnormalized fully separable state. Its trace equals one, because a transposition does not change the trace and $\Gamma_{i,0}+\Gamma_{i,1}$ preserves it, so $\rho_\eff$ is a fully separable state. The same two facts show that tracing out a lab $k$ of $\rho_\eff$,
\begin{align}
&\quad \tr_k\big[(\Gamma_{k,0}+T\circ\Gamma_{k,1})(\Omega)\big] \nonumber\\
&=\tr_k\big[(\Gamma_{k,0}+\Gamma_{k,1})(\Omega)\big]=\tr_{L_k}\Omega ,
\end{align}
gives the effective state of the remaining labs built from the corresponding marginal of $\Psi$. All marginals of $\rho_\eff$ are thus fully separable states as well, and a violated entanglement criterion contradicts the assumption that $\Psi$ is fully separable.

For the first part of Theorem~\ref{thm:gme}, let $\Psi=\sum_kq_k\Psi_k$ be biseparable, with every $\Psi_k$ a product across some cut of the labs into two groups. The local maps keep each $\Psi_k$ a product across the same cut, so every $\sigma_{\bm f}$ is a positive combination of biseparable states. The partial transpose is its own adjoint with respect to the trace, $\tr[W\,T_{\bm f}(\sigma)]=\tr(W^{T_{\bm f}}\sigma)$, and therefore
\begin{align}
\tr(W\rho_\eff)=\sum_{\bm f}\tr\!\big(W^{T_{\bm f}}\sigma_{\bm f}\big)\ge0
\label{eq:em3}
\end{align}
for every conjugation robust $W$. A negative value is impossible for a biseparable $\Psi$, which proves the certificate. A conjugation robust witness is thus one that cannot be fooled when an adversary silently complex conjugates some of the labs.

We now show that fidelity witnesses have this property. Let $S$ be a nonempty proper subset of labs and write the Schmidt decomposition of $\ket\psi$ across the cut between $S$ and its complement $\bar S$, $\ket\psi=\sum_k\sqrt{\lambda_k}\ket{k}_S\ket{k}_{\bar S}$. Transposing the factor on $S$ in $\ket\psi\bra\psi=\sum_{k,l}\sqrt{\lambda_k\lambda_l}\ket k\bra l_S\otimes\ket k\bra l_{\bar S}$ exchanges $k$ and $l$ on $S$ only,
\begin{align}
(\ket\psi\bra\psi)^{T_S}=\sum_{k,l}\sqrt{\lambda_k\lambda_l}\,\ket{l}\bra{k}_S\otimes\ket{k}\bra{l}_{\bar S},
\label{eq:em4}
\end{align}
and its action on the product basis follows by inspection,
\begin{align}
(\ket\psi\bra\psi)^{T_S}\ket m\ket m&=\lambda_m\ket m\ket m,\nonumber\\
(\ket\psi\bra\psi)^{T_S}\ket k\ket l&=\sqrt{\lambda_k\lambda_l}\,\ket l\ket k\qquad(k\ne l).
\end{align}
The vectors $\ket m\ket m$ are eigenvectors with eigenvalues $\lambda_m$. For $k\ne l$ the operator swaps $\ket k\ket l$ and $\ket l\ket k$, so on their span it acts as $\sqrt{\lambda_k\lambda_l}$ times the Pauli matrix $X$ and has the eigenvalues $\pm\sqrt{\lambda_k\lambda_l}$. Since $\sqrt{\lambda_k\lambda_l}\le(\lambda_k+\lambda_l)/2$, no eigenvalue exceeds the largest Schmidt coefficient $\max_k\lambda_k$. This coefficient is the largest squared overlap of $\ket\psi$ with a product state across the cut, and it cannot exceed $\alpha_\psi$, the largest squared overlap with any biseparable pure state \cite{Bourennane2004}. Hence
\begin{align}
W_\psi^{T_S}=\alpha_\psi\id-(\ket\psi\bra\psi)^{T_S}\ge0 ,
\end{align}
and $\tr(W_\psi^{T_S}\tau)\ge0$ holds for every state $\tau$, biseparable or not. Physically, a partial transpose cannot make a pure state look more entangled across a cut than its Schmidt coefficients allow, and the fidelity threshold already lies at this level. For $S$ empty the condition is the witness property itself. For $S$ equal to all labs, $W_\psi^{T}=\alpha_\psi\id-\ket{\psi^*}\bra{\psi^*}$ is the fidelity witness of the complex conjugate state, whose threshold is the same $\alpha_\psi$ because complex conjugation maps biseparable pure states onto biseparable pure states.

Witnesses without $Y$ are even simpler. The matrices $\id$, $X$ and $Z$ are real and symmetric, so every Pauli string built from them, and every witness that combines such strings, is unchanged by any partial transpose. For these witnesses conjugation robustness is the witness property itself. They never ask a station for $Y$, and so they are blind to the hidden flag. This completes the proof.

\section{Proof of Theorem~\ref{thm:nogo}}\label{em:nogo}

The proof is a simulation argument. If the source $\rho$ can be turned into $\sigma$ by local operations with shared randomness, then devices that receive $\rho$ can perform this conversion themselves and afterwards behave honestly. Their record is then indistinguishable from the record of honest devices that receive $\sigma$, and no test can tell the two situations apart.

Suppose, to the contrary, that $\rho\to\sigma$ while $\rho\notin\mathcal P$, and let
\begin{align}
\Lambda=\sum_\lambda p_\lambda\bigotimes_i\Lambda_{i,\lambda},\qquad\Lambda(\rho)=\sigma,
\end{align}
be the LOSR map. Devices that receive $\rho$ read the value of $\lambda$ from their shared randomness, apply $\Lambda_{i,\lambda}$ to their shares and then teleport honestly into ideal stations with ideal reference pairs. Their test rounds are exactly those of honest devices. By the converse of Theorem~\ref{thm:reduction}, applied for every $\lambda$ and averaged over $\lambda$, their shadow rounds are distributed as the honest shadow of $\Lambda(\rho)=\sigma$. The complete record is therefore distributed exactly as the record of honest devices with source $\sigma$, and the test accepts both with the same probability,
\begin{align}
&\Pr\big[\text{accept}\,\big|\,\rho,\ \text{simulating devices}\big]\nonumber\\
&\qquad=\Pr\big[\text{accept}\,\big|\,\sigma,\ \text{honest devices}\big].
\end{align}
Since $\rho\notin\mathcal P$, soundness bounds the left-hand side by $\gamma$, whereas completeness on $\sigma$ requires the right-hand side to exceed $\gamma$. This contradiction proves the first statement. For the second statement let $\rho_0\notin\mathcal P$ and let $\tau$ be fully separable. The LOSR map that discards its input and prepares $\tau$ from shared randomness takes $\rho_0$ to $\tau$. If honest devices with source $\tau$ made the test accept with probability larger than $\gamma$, the test would be complete on $\tau$, and the first statement would place $\rho_0$ in $\mathcal P$. This completes the proof.

\section{Proof of Lemma~\ref{lem:ball}, Theorem~\ref{thm:robust} and witnesses of higher weight}\label{sm:robustproof}

For exact Pauli stations the three corrected averages of a lab form the Bloch vector of the teleported qubit, and its length is at most one because three anticommuting observables cannot all take definite values at the same time \cite{Wehner2008}. An imperfect station spoils this uncertainty relation only to the extent that its observables fail to anticommute, and Lemma~\ref{lem:ball} makes this precise. Theorem~\ref{thm:robust} then follows from a geometric observation. A witness for two labs is nonnegative whenever it is evaluated on two vectors inside the Bloch ball, and vectors that stick out of the ball by a little can be shrunk back into it at a price proportional to the excess.

\subsection{Proof of Lemma~\ref{lem:ball}}

The corrected sign of setting $a$ is $(-1)^{b'}=(-1)^b(-1)^{s(e,a)}$, so its expectation in the lab state $\varrho$ is
\begin{align}
u_a=\sum_e(-1)^{s(e,a)}\tr\big(\varrho\,E_eR_a\big)=\tr\big(\varrho\,D_aR_a\big),
\end{align}
with the device corrections $D_a=\sum_e(-1)^{s(e,a)}E_e$. These are contractions, $-\id\le D_a\le\id$, and they commute with the station observables because they act on other systems. In the same way the expected estimate of a Pauli string $\bm P$ is the correlator $\langle\bigotimes_iR^{(i)}_{P_i}D^{(i)}_{P_i}\rangle_\Psi$. After a Naimark dilation, which changes no statistics, the station observables are dichotomic, $R_a^2=\id$. To bound the length of $\bm u$ we bound its component along an arbitrary unit vector $\bm n$,
\begin{align}
\bm n\cdot\bm u=\sum_e\tr\big(\varrho\,E_eC_e\big),\qquad C_e=\sum_an_a(-1)^{s(e,a)}R_a ,
\label{eq:em5a}
\end{align}
where $E_e$ acts on the device and $C_e$ on the station. We write $E_eC_e=E_e^{1/2}\,(E_e^{1/2}C_e)$ and apply the Cauchy-Schwarz inequality, first to each trace and then to the sum over $e$,
\begin{align}
\bm n\cdot\bm u&\le\sum_e\big[\tr(\varrho E_e)\big]^{1/2}\big[\tr(\varrho E_eC_e^2)\big]^{1/2}\nonumber\\
&\le\Big[\sum_e\tr(\varrho E_e)\Big]^{1/2}\Big[\sum_e\tr(\varrho E_eC_e^2)\Big]^{1/2}\nonumber\\
&=\Big[\sum_e\tr(\varrho E_eC_e^2)\Big]^{1/2},
\label{eq:em5}
\end{align}
where the last step uses $\sum_eE_e=\id$. The square of $C_e$ is where the anticommutators enter. With $R_a^2=\id$ and $\sum_an_a^2=1$,
\begin{align}
C_e^2=\id+\sum_{a<b}n_an_b(-1)^{s(e,a)+s(e,b)}\{R_a,R_b\},
\end{align}
so that for exact Pauli observables $C_e^2=\id$ and the vector stays in the ball. In general we introduce the contractions $K_{ab}=\sum_e(-1)^{s(e,a)+s(e,b)}E_e$, which commute with $\{R_a,R_b\}$, and one more Cauchy-Schwarz step gives
\begin{align}
\sum_e\tr(\varrho E_eC_e^2)&=1+\sum_{a<b}n_an_b\tr\!\big(\varrho\,K_{ab}\{R_a,R_b\}\big)\nonumber\\
&\le1+\sum_{a<b}|n_an_b|\,\eta_{ab},
\label{eq:em6}
\end{align}
with $\eta_{ab}=[\tr(\varrho\{R_a,R_b\}^2)]^{1/2}$. Since $(\sum_a|n_a|)^2=1+2\sum_{a<b}|n_an_b|\le3$, we have $\sum_{a<b}|n_an_b|\le1$, and the right-hand side is at most $1+\max_{a<b}\eta_{ab}=1+\eta_\varrho$. Choosing $\bm n=\bm u/|\bm u|$ and combining Eqs.~\eqref{eq:em5} and \eqref{eq:em6} gives $|\bm u|^2\le1+\eta_\varrho$, which completes the proof of Lemma~\ref{lem:ball}.

For the averaging step below we need a slightly sharper form. Instead of the maximum we may bound the sum in Eq.~\eqref{eq:em6} with the Cauchy-Schwarz inequality,
\begin{align}
\sum_{a<b}|n_an_b|\,\eta_{ab}\le\Big[\sum_{a<b}n_a^2n_b^2\Big]^{1/2}\Big[\sum_{a<b}\eta_{ab}^2\Big]^{1/2}\le\Big[\frac13\sum_{a<b}\eta_{ab}^2\Big]^{1/2},
\end{align}
where we used $\sum_{a<b}n_a^2n_b^2=\frac12[1-\sum_an_a^4]\le\frac13$, which holds because $\sum_an_a^4\ge\frac13$ for a unit vector in three dimensions. Hence $|\bm u|^2\le1+\eta^{\rm rms}_\varrho$ with the root mean square $\eta^{\rm rms}_\varrho=[\sum_{a<b}\eta_{ab}^2/3]^{1/2}\le\eta_\varrho$.

\subsection{Proof of Theorem~\ref{thm:robust}}

Let the marginal of $\Psi$ on labs $i$ and $j$ be separable, $\sum_\lambda p_\lambda\varrho^{(i)}_\lambda\otimes\varrho^{(j)}_\lambda$. For a product term the expected estimate of every Pauli string factorizes into the averages of the two labs, so the expected estimate of $W$ is $\sum_\lambda p_\lambda f(\bm u_\lambda,\bm v_\lambda)$ with
\begin{align}
f(\bm u,\bm v)=w_0+\bm a\cdot\bm u+\bm b\cdot\bm v+\bm u^TC\bm v ,
\label{eq:s10}
\end{align}
where $\bm u_\lambda$ and $\bm v_\lambda$ are the vectors of Lemma~\ref{lem:ball} for $\varrho^{(i)}_\lambda$ and $\varrho^{(j)}_\lambda$. For two vectors $\hat{\bm u}$ and $\hat{\bm v}$ inside the unit ball, $f(\hat{\bm u},\hat{\bm v})=\tr(W\rho_{\hat u}\otimes\rho_{\hat v})$ is the value of $W$ on the product of the two qubit states with these Bloch vectors, and it is nonnegative because $W$ is a witness. We therefore shrink the actual vectors into the ball. We write $\bm u_\lambda=r_\lambda\hat{\bm u}$ with $r_\lambda=\max(1,|\bm u_\lambda|)$ and $\bm v_\lambda=s_\lambda\hat{\bm v}$ with $s_\lambda=\max(1,|\bm v_\lambda|)$, so that $|\hat{\bm u}|,|\hat{\bm v}|\le1$. The change of $f$ under this rescaling is
\begin{align}
&f(\bm u_\lambda,\bm v_\lambda)-f(\hat{\bm u},\hat{\bm v})\nonumber\\
&=(r_\lambda-1)\,\bm a\cdot\hat{\bm u}+(s_\lambda-1)\,\bm b\cdot\hat{\bm v}
+(r_\lambda s_\lambda-1)\,\hat{\bm u}^TC\hat{\bm v}\nonumber\\
&\ge-(r_\lambda-1)\|\bm a\|-(s_\lambda-1)\|\bm b\| -(r_\lambda s_\lambda-1)\|C\| ,
\label{eq:em8}
\end{align}
where we used $|\bm a\cdot\hat{\bm u}|\le\|\bm a\|$ and $|\hat{\bm u}^TC\hat{\bm v}|\le\|C\|$ for vectors of length at most one. Since $f(\hat{\bm u},\hat{\bm v})\ge0$, the right-hand side of Eq.~\eqref{eq:em8} is a lower bound on $f(\bm u_\lambda,\bm v_\lambda)$ itself. Lemma~\ref{lem:ball} in its sharper form bounds the stretch factors by $r_\lambda\le(1+\eta_{i,\lambda})^{1/2}$ and $s_\lambda\le(1+\eta_{j,\lambda})^{1/2}$, where $\eta_{i,\lambda}$ and $\eta_{j,\lambda}$ are the root mean squares $\eta^{\rm rms}$ for $\varrho^{(i)}_\lambda$ and $\varrho^{(j)}_\lambda$. With $\sqrt{1+x}\le1+x/2$ and with the inequality between the geometric and the arithmetic mean,
\begin{align}
r_\lambda-1&\le\tfrac12\,\eta_{i,\lambda},\nonumber\\
r_\lambda s_\lambda-1&\le\big[(1+\eta_{i,\lambda})(1+\eta_{j,\lambda})\big]^{1/2}-1\le\tfrac12\big(\eta_{i,\lambda}+\eta_{j,\lambda}\big),
\end{align}
and similarly $s_\lambda-1\le\eta_{j,\lambda}/2$. Inserting these into Eq.~\eqref{eq:em8} gives
\begin{align}
f(\bm u_\lambda,\bm v_\lambda)\ge-\frac{\eta_{i,\lambda}\|\bm a\|+\eta_{j,\lambda}\|\bm b\|}{2}-\frac{\eta_{i,\lambda}+\eta_{j,\lambda}}{2}\,\|C\| .
\end{align}
It remains to average over $\lambda$, and here the root mean square pays off. An adversary may mix many states, while the test rounds only see their average, the marginal $\sum_\lambda p_\lambda\varrho^{(i)}_\lambda$ of lab $i$. The quantity $\eta_{ab,\lambda}^2=\tr(\varrho^{(i)}_\lambda\{R_a,R_b\}^2)$ is linear in the state, and the square root is concave, so
\begin{align}
\sum_\lambda p_\lambda\,\eta_{i,\lambda}\le\Big[\frac13\sum_{a<b}\sum_\lambda p_\lambda\eta_{ab,\lambda}^2\Big]^{1/2}=\Big[\frac13\sum_{a<b}\eta_{ab}^2\Big]^{1/2}\le\eta_i ,
\end{align}
where $\eta_{ab}$ now refers to the marginal state of lab $i$. The same holds for lab $j$. Averaging the bound on $f$ over $\lambda$ therefore yields Eq.~\eqref{eq:robust}, which completes the proof.

\subsection{Witnesses of higher weight}

The same rescaling works for witnesses that act on more than two labs, as long as the source is fully separable. Let $\Psi=\sum_\lambda p_\lambda\bigotimes_i\varrho^{(i)}_\lambda$, and write as above $\bm u^{(i)}_\lambda=r_{i,\lambda}\hat{\bm u}^{(i)}_\lambda$ with $|\hat{\bm u}^{(i)}_\lambda|\le1$ and $r_{i,\lambda}\le(1+\eta_{i,\lambda})^{1/2}$, where $\eta_{i,\lambda}\le2$ because the norm of an anticommutator of two dichotomic observables is at most $2$. A witness $W=\sum_{\bm P}w_{\bm P}\bm P$ is nonnegative on product states, and every product of components of the shrunk vectors has modulus at most one. Replacing each $\bm u^{(i)}_\lambda$ by $\hat{\bm u}^{(i)}_\lambda$ therefore changes the contribution of a string $\bm P$ by at most $|w_{\bm P}|$ times the excess of the product of stretch factors over one, so that
\begin{align}
\mathbb E\big[\hat W\big]\ge-\sum_{\bm P}|w_{\bm P}|\sum_\lambda p_\lambda\Big(\prod_{i\in{\rm supp}\bm P}r_{i,\lambda}-1\Big).
\label{eq:s9}
\end{align}
For a string of weight $k$ the inequality between the geometric and the arithmetic mean gives $\prod_i(1+\eta_{i,\lambda})^{1/2}\le(1+m_\lambda)^{k/2}$, where $m_\lambda$ is the mean of $\eta_{i,\lambda}$ over the support. For $k=1$ we have $(1+m)^{1/2}-1\le m/2$. For $k\ge2$ the function $(1+m)^{k/2}-1$ is convex and vanishes at $m=0$, so on the interval $[0,2]$ it lies below its chord,
\begin{align}
(1+m)^{k/2}-1\le\frac{3^{k/2}-1}{2}\,m .
\end{align}
Averaging over $\lambda$ with $\sum_\lambda p_\lambda m_\lambda\le\max_i\eta_i$ gives
\begin{align}
\mathbb E\big[\hat W\big]\ge-\max_i\eta_i\sum_{\bm P}|w_{\bm P}|\,c_{|{\rm supp}\bm P|},
\end{align}
with $c_1=1/2$ and $c_k=(3^{k/2}-1)/2$. For $k=2$ the constant equals one, and the bound reproduces Eq.~\eqref{eq:robust} up to the finer treatment of the local terms.

\subsection{Attainability of the $\sqrt{\varepsilon}$ scaling}

The square-root dependence on the CHSH deficit in Eq.~\eqref{eq:kappa} and Theorem~\ref{thm:robust} cannot be improved, and a simple tilted station shows why. Let the station measure
\begin{align}
R_Z=\cos\tfrac\theta2\,Z+\sin\tfrac\theta2\,X,\qquad R_X=\cos\tfrac\theta2\,X+\sin\tfrac\theta2\,Z
\end{align}
on its qubit, so that the two Bloch vectors enclose the angle $\pi/2-\theta$ instead of a right angle. With a maximally entangled reference and the best device observables the CHSH value of this pair of settings is $2\sqrt2\cos(\theta/2)$, and the deficit is
\begin{align}
\varepsilon=2\sqrt2\big[1-\cos\tfrac\theta2\big]=\frac{\theta^2}{2\sqrt2}+O(\theta^4).
\end{align}
A device that teleports the pure state with Bloch vector $(1,0,1)/\sqrt2$, which points between the two tilted axes, produces the averages $u_X=u_Z=(\cos\tfrac\theta2+\sin\tfrac\theta2)/\sqrt2$, and therefore
\begin{align}
|\bm u|^2=1+\sin\theta=1+2^{3/4}\sqrt\varepsilon+O(\varepsilon).
\end{align}
The deficit is quadratic in the tilt while the gain in length is linear in it. The excess of $|\bm u|^2$ over one, and with it the bias of a witness evaluated on a product state, is therefore of order $\sqrt\varepsilon$, as in Lemma~\ref{lem:ball} and Theorem~\ref{thm:robust}.

\section{Robustness beyond pairs and devices with memory}\label{em:beyond}

Theorem~\ref{thm:robust} covers witnesses for pairs of labs, and this appendix explains how its idea extends in three directions, each worked out in one of the following appendices. For witnesses without $Y$ the stations need only $X$ and $Z$ and one CHSH test each. Jordan's lemma \cite{Masanes2006} splits the two station observables into real qubit blocks whose average tilt is fixed by the CHSH deficit $\varepsilon_i$, and Theorem~\ref{thm:xzS} of Appendix~\ref{sm:xzproof} turns this into a sharp end-to-end bound, in which each Pauli string $\bm P$ of the witness moves the estimate by at most $|w_{\bm P}|\,2^{-1/4}\sqrt{\varepsilon_i}$ for every lab $i$ in its support. Combined with Theorem~\ref{thm:gme}, it makes the two-setting GHZ witness robust, although at a steep price in station quality, see Fig.~\ref{fig:ghznoise}. Witnesses with $Y$ obey the isometric bound of Appendix~\ref{sm:robust}.

The second direction concerns devices with memory. Lemma~\ref{lem:ball}, Eq.~\eqref{eq:kappa}, Theorem~\ref{thm:robust} and Theorem~\ref{thm:xzS} hold for every state that the devices prepare, and hence round by round when the devices keep memories. They are also concave in the CHSH deficits, which enter through their mean over the three tests of a lab. Because the user draws the settings uniformly, the second moment of every single-round estimate is bounded whatever the devices do, and Freedman's martingale inequality \cite{Freedman1975} gives certificates without assuming independent rounds and without the entropy accumulation of DI key distribution \cite{ArnonFriedman2018}, see Theorem~\ref{thm:memory} in Appendix~\ref{sm:selftest}.

Finally, we tested the end-to-end certificate against an explicit adversary. A simulated adversary that sends a separable state into stations with tilted $X$ and $Z$ observables makes the singlet witness falsely certified in most runs once the CHSH deficit exceeds about $10^{-4}$, unless the shift of Eq.~\eqref{eq:robust} is applied. With the shift the end-to-end certificate never fires, and the bound with exact anticommutators lies within a factor $1.15$ of the attack, see Appendix~\ref{sm:numerics} and Fig.~\ref{fig:adversary} \cite{Code}.

\section{Witnesses without $Y$ and the robust GHZ certificate}\label{sm:xzproof}

For witnesses without $Y$ the stations need only the settings $X$ and $Z$. Two dichotomic observables have a simple structure, which allows a sharp bound on the bias of the estimate.

\begin{theorem}\label{thm:xzS}
Let station $i$ measure only $X$ and $Z$, and let $\varepsilon_i$ be the CHSH deficit of its test rounds, whose finite-data upper bound is given in Appendix~\ref{sm:selftest}. For every witness $W=\sum_{\bm P}w_{\bm P}\bm P$ built from $\id$, $X$ and $Z$,
\begin{align}
\big|\mathbb E\big[\hat W\big]-\tr(W\rho_\eff)\big|\le\sum_{\bm P}|w_{\bm P}|\sum_{i\in{\rm supp}\bm P}\delta_i ,
\label{eq:xz}
\end{align}
with $\delta_i=2^{-1/4}\sqrt{\varepsilon_i}$ and $\rho_\eff=\bigotimes_i\Lambda_i(\Psi)$ for local channels $\Lambda_i$.
\end{theorem}

The proof follows the physical picture closely. A station with two settings is, block by block, a qubit whose two measurement axes are tilted away from a right angle. The CHSH deficit measures the average tilt, a small tilt means that the station observables act on the state almost like exact Pauli observables, and an exact station leads back to Theorem~\ref{thm:reduction}. We purify the state of all labs and write $\Psi$ for the resulting vector.

After a Naimark dilation the station observables $R_X$ and $R_Z$ are dichotomic. By Jordan's lemma \cite{Masanes2006} the station space then splits into blocks of dimension at most two that both observables leave invariant. A one-dimensional block can be embedded into a two-dimensional one outside the support of the state, so all blocks are qubits, which we label by $j$. In block $j$ the two observables are $\bm r\cdot\bm\sigma$ and $\bm r'\cdot\bm\sigma$, with real unit vectors in the $x$-$z$ plane that enclose some angle $\pi/2-\theta_j$. In a frame whose axes bisect them symmetrically,
\begin{align}
R_Z&=\cos\tfrac{\theta_j}{2}\,Z+\sin\tfrac{\theta_j}{2}\,X,\nonumber\\
R_X&=\cos\tfrac{\theta_j}{2}\,X+\sin\tfrac{\theta_j}{2}\,Z ,
\label{eq:em9}
\end{align}
as one verifies from the scalar product $2\sin\tfrac{\theta_j}{2}\cos\tfrac{\theta_j}{2}=\sin\theta_j=\cos(\pi/2-\theta_j)$ of the two Bloch vectors. We compare them with the ideal observables $\sigma_X=\bigoplus_jX$ and $\sigma_Z=\bigoplus_jZ$, which act on the qubit $Q$ that labels the position within each block. Since $\{X,Z\}=0$, the cross terms vanish when the difference is squared, and
\begin{align}
(R_x-\sigma_x)^2&=\bigoplus_j\Big[\big(1-\cos\tfrac{\theta_j}{2}\big)^2+\sin^2\tfrac{\theta_j}{2}\Big]\id\nonumber\\
&=\bigoplus_j2\big(1-\cos\tfrac{\theta_j}{2}\big)\id .
\label{eq:em10}
\end{align}
The distance between the actual and the ideal observable in block $j$ is thus fixed by the tilt $\theta_j$ alone.

The CHSH test measures the tilt. With the device observables $B_0$ and $B_1$, the CHSH operator $\mathcal B=R_Z(B_0+B_1)+R_X(B_0-B_1)$ is block diagonal on the station side, and expanding its square with $R_x^2=B_k^2=\id$ gives
\begin{align}
\mathcal B^2=4\,\id-[R_Z,R_X]\otimes[B_0,B_1].
\end{align}
In block $j$ the commutator of the station observables has the norm $\|[R_Z,R_X]\|=2\sin(\pi/2-\theta_j)=2\cos\theta_j$, and the commutator of the device observables has norm at most $2$. Hence
\begin{align}
\|\mathcal B\|^2\le4+4\cos\theta_j=8\cos^2\tfrac{\theta_j}{2}
\end{align}
in that block, which is the Tsirelson bound reduced by the tilt. With $p_j$ the weight of block $j$ in $\Psi$, the observed CHSH value obeys
\begin{align}
2\sqrt2-\varepsilon\le2\sqrt2\sum_jp_j\cos\tfrac{\theta_j}{2},
\label{eq:em11}
\end{align}
that is, $\sum_jp_j[1-\cos(\theta_j/2)]\le\varepsilon/(2\sqrt2)$. Together with Eq.~\eqref{eq:em10} this bounds how far the actual observable moves the state away from the ideal one,
\begin{align}
\big\|(R_x-\sigma_x)\Psi\big\|^2=2\sum_jp_j\big[1-\cos\tfrac{\theta_j}{2}\big]\le\frac{\varepsilon}{\sqrt2},
\end{align}
and hence $\|(R_x-\sigma_x)\Psi\|\le2^{-1/4}\sqrt\varepsilon=\delta$ for both settings.

It remains to replace the actual observables by the ideal ones inside the estimate. The expected estimate of a Pauli string $\bm P$ is $\langle\bigotimes_{i\in{\rm supp}\bm P}R^{(i)}_{P_i}D^{(i)}_{P_i}\rangle_\Psi$, with the contractions $D^{(i)}$ of Appendix~\ref{sm:robustproof}. We exchange the station observables one lab at a time, which is a telescoping sum,
\begin{align}
& \quad \bigotimes_{i}R_iD_i-\bigotimes_i\sigma_iD_i\nonumber\\
&=\sum_{k}\Big(\bigotimes_{i<k}\sigma_iD_i\Big)\otimes(R_k-\sigma_k)D_k\otimes\Big(\bigotimes_{i>k}R_iD_i\Big),
\end{align}
where we abbreviated $R_i=R^{(i)}_{P_i}$ and $\sigma_i=\sigma^{(i)}_{P_i}$. In the $k$th term all factors other than $R_k-\sigma_k$ are contractions on other systems, which we collect in an operator $M$ that commutes with $R_k-\sigma_k$. The Cauchy-Schwarz inequality then gives
\begin{align}
\Big|\bra\Psi M\big(R_k-\sigma_k\big)\ket\Psi\Big|\le\|M^\dagger\Psi\|\,\big\|\big(R_k-\sigma_k\big)\Psi\big\|\le\delta_k ,
\label{eq:s11}
\end{align}
so the total change is at most $\sum_{i\in{\rm supp}\bm P}\delta_i$. After all replacements the stations measure exact real Pauli observables, no flag appears, and the argument of Appendix~\ref{em:reduction} gives $\tr(\bm P\rho_\eff)$ with $\rho_\eff=\bigotimes_i\Lambda_i(\Psi)$. Summing over the Pauli expansion with the weights $|w_{\bm P}|$ proves Eq.~\eqref{eq:xz}. A single tilted block with a maximally entangled reference turns Eq.~\eqref{eq:em11} into an equality, so the bound on $\delta_i$ is attained. This completes the proof.

\begin{figure}[t]
\centering
\includegraphics[width=0.9\columnwidth]{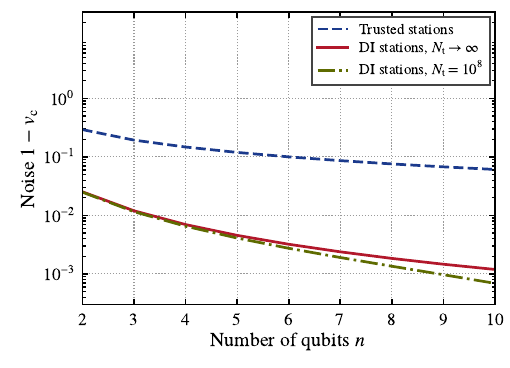}
\caption{\justifying\small Largest tolerated noise $1-v_{\rm c}$ of the reference pairs for certifying GME of GHZ states with the two-setting stabilizer witness, Eq.~\eqref{eq:ghzrobust}, with infinitely many (solid crimson) and $10^8$ (dash-dotted olive) test rounds, compared with trusted stations (dashed navy). The two DI curves nearly coincide on this scale.}
\label{fig:ghznoise}
\end{figure}

As an application we make the two-setting GHZ witness of Ref.~\cite{Toth2005} robust,
\begin{align}
W=2\id-X^{\otimes n}-2^{2-n}\sum_{|S|\,{\rm even}}Z_S .
\end{align}
The string $X^{\otimes n}$ has weight one and support $n$, and the $2^{n-1}$ strings $Z_S$ with even $|S|$ have weight $2^{2-n}$ and total support $\sum_{|S|\,{\rm even}}|S|=n2^{n-2}$, so that the sum in Eq.~\eqref{eq:xz} is
\begin{align}
\sum_{\bm P}|w_{\bm P}|\,|{\rm supp}\,\bm P|=n+n=2n .
\end{align}
For honest devices with references of visibility $v$ every teleported qubit is depolarized, $\langle X^{\otimes n}\rangle=v^n$ and $\langle Z_S\rangle=v^{|S|}$ for even $|S|$. With $\sum_{k\ {\rm even}}\binom nkv^k=[(1+v)^n+(1-v)^n]/2$ the ideal value is
\begin{align}
\tr(W\rho_\eff)=2-v^n-2^{1-n}\big[(1+v)^n+(1-v)^n\big].
\end{align}
By Theorem~\ref{thm:xzS} the measured value lies at most $2n\max_i\delta_i$ above it, and by Theorem~\ref{thm:gme} a negative value certifies GME. GME of the $n$-qubit GHZ state is therefore certified whenever
\begin{align}
2-v^n-2^{1-n}\big[(1+v)^n+(1-v)^n\big]+2n\max_i\delta_i<0 ,
\label{eq:ghzrobust}
\end{align}
with $\delta_i=2^{-1/4}[2\sqrt2(1-v)+t]^{1/2}$ and $t$ the statistical term of Appendix~\ref{sm:selftest}. For $n=2$ and $t=0$ one has $\delta_i=\sqrt2\sqrt{1-v}$, and the condition reads $1-2v^2+4\sqrt2\sqrt{1-v}<0$, which holds for $v\ge0.975$. The resulting tolerated noise, shown in Fig.~\ref{fig:ghznoise}, is $2.5\%$ for $n=2$, $1.2\%$ for $n=3$ and $0.12\%$ for $n=10$, against $29\%$ to $6\%$ for trusted stations. The penalty grows linearly with $n$ while the margin of the witness shrinks, so robust GME certificates of large GHZ states need stations far better than present ones \cite{Code}.

\section{Isometric robustness for witnesses with $Y$}\label{sm:robust}

Theorem~\ref{thm:robust} covers witnesses for the separability of labs and Theorem~\ref{thm:xzS} covers witnesses without $Y$. General GME witnesses contain $Y$ and act on entangled blocks of labs, and for them we use the isometric form of robust self-testing. Let $\ket\Psi$ purify the state of all labs and let isometries $V_i$ satisfy
\begin{align}
\big\|\big(V_iR^{(i)}_{a}-\tilde\sigma_{a}V_i\big)\ket\Psi\big\|\le\delta
\label{eq:s6}
\end{align}
for every station and setting, where $\tilde\sigma_a$ are the ideal flagged observables of Eq.~\eqref{eq:Ptilde}. The expected estimate of a Pauli string $\bm P$ on a set $S$ of $k$ labs is $\bra\Psi\bigotimes_{i\in S}R^{(i)}_{P_i}D^{(i)}_{P_i}\ket\Psi$. We replace the station observables one lab at a time by $V_i^\dagger\tilde\sigma_{P_i}V_i$, exactly as in the telescoping sum of Appendix~\ref{sm:xzproof}, and by the Cauchy-Schwarz inequality of Eq.~\eqref{eq:s11} each step changes the estimate by at most $\delta$. After $k$ steps the stations are ideal up to the flag, and the expectation is that of Theorem~\ref{thm:reduction}, so that
\begin{align}
\big|\mathbb E\big[\hat W\big]-\tr(W\rho_\eff)\big|\le\delta\sum_{\bm P}|w_{\bm P}|\,|{\rm supp}\,\bm P| .
\label{eq:s7}
\end{align}
Combined with Theorem~\ref{thm:gme} this gives robust GME certificates. Known robust self-testing statements provide $\delta$ of the order of the square root of the Bell deficit \cite{Kaniewski2016,Bowles2018PRA,Supic2020}, with less explicit constants than Theorem~\ref{thm:xzS}.

\section{Station tests and their statistics}\label{sm:selftest}

This appendix describes the test rounds, derives the finite-data bound on the CHSH deficits, proves Eq.~\eqref{eq:kappa}, and shows how the certificates survive devices with memory. In test rounds the station measures with the same three settings as in shadow rounds, and the device measures its reference half with one of six settings $y=(ab,\pm)$ with $a<b$. The test evaluates \cite{Acin2016}
\begin{align}
\beta&=\sum_{a<b}\mathcal B_{ab},\nonumber\\
\mathcal B_{ab}&=\big\langle R_a(B_{ab,+}+B_{ab,-})\big\rangle+\big\langle R_b(B_{ab,+}-B_{ab,-})\big\rangle,
\label{eq:s4}
\end{align}
the sum of three CHSH expressions with the maximal quantum value $6\sqrt2$. Maximal violation self-tests $\ket{\Phi^+}$ and the station observables $X$, $Y$ and $Z$ up to local isometries and the conjugation flag of Eq.~\eqref{eq:flagY} \cite{Acin2016,Bowles2018PRA}. The robust analysis uses only the three deficits $\varepsilon_{ab}=2\sqrt2-\mathcal B_{ab}$, through Eq.~\eqref{eq:kappa}.

With uniform settings, $x$ from three and $y$ from six values, each of the eighteen setting pairs occurs with probability $1/18$, and a test round provides the unbiased estimate $Z_{ab}=18\,c_{ab}(x,y)\,r\,d$ of $\mathcal B_{ab}$, where $r,d=\pm1$ are the outcomes and $c_{ab}(x,y)\in\{0,\pm1\}$ are the CHSH coefficients. Since $c_{ab}\ne0$ for four of the eighteen setting pairs, the second moment and the range are
\begin{align}
\mathbb E\big[Z_{ab}^2\big]=\frac{4\times18^2}{18}=72,\qquad\big|Z_{ab}-\mathcal B_{ab}\big|\le18+2\sqrt2 ,
\end{align}
whatever the devices do. Bernstein's inequality with a union bound over the $3n$ deficits then gives, with probability at least $1-\xi_{\rm t}$, the upper confidence bound
\begin{align}
\varepsilon_{ab}\le\hat\varepsilon_{ab}+\sqrt{\frac{144\ln(3n/\xi_{\rm t})}{N_{\rm t}}}+\frac{2(18+2\sqrt2)\ln(3n/\xi_{\rm t})}{3N_{\rm t}}
\label{eq:s5}
\end{align}
from $N_{\rm t}$ test rounds, where $\hat\varepsilon_{ab}$ is the observed deficit. For $n=10$ and $\xi_{\rm t}=0.01$ the statistical term equals $1.1\times10^{-2}$, $3.4\times10^{-3}$ and $1.1\times10^{-3}$ for $N_{\rm t}=10^7$, $10^8$ and $10^9$, while honest references of visibility $v$ have the deficits $2\sqrt2(1-v)$. Stations that measure only $X$ and $Z$, as in Theorem~\ref{thm:xzS}, run one CHSH test with two settings on each side. Its single-round estimate takes the values $\pm4$ with second moment $16$, and the corresponding bound reads
\begin{align}
\varepsilon\le\hat\varepsilon+\sqrt{\frac{32\ln(n/\xi_{\rm t})}{N_{\rm t}}}+\frac{2(4+2\sqrt2)\ln(n/\xi_{\rm t})}{3N_{\rm t}},
\end{align}
which enters Fig.~\ref{fig:ghznoise}.

\subsection{Proof of Eq.~\eqref{eq:kappa}}

The bound~\eqref{eq:kappa} expresses a familiar fact. A CHSH value close to Tsirelson's bound forces the two station observables to behave on the state almost like two anticommuting observables of the device, and observables that are close to anticommuting ones nearly anticommute themselves. To make this quantitative we use the standard sum of squares decomposition of the CHSH operator \cite{Kaniewski2016,Supic2020}. Let $A_0$ and $A_1$ be two station observables and $B_0$ and $B_1$ the device observables of the corresponding CHSH test, $\mathcal B=A_0(B_0+B_1)+A_1(B_0-B_1)$. With
\begin{align}
\tilde X=\frac{B_0+B_1}{\sqrt2},\qquad\tilde Z=\frac{B_0-B_1}{\sqrt2},
\end{align}
which anticommute and have norm at most $\sqrt2$, expanding the squares shows that
\begin{align}
2\sqrt2\,\id-\mathcal B=\tfrac{1}{\sqrt2}\Big[\big(A_0-\tilde X\big)^2+\big(A_1-\tilde Z\big)^2\Big].
\label{eq:s12}
\end{align}
Taking the expectation in $\Psi$ and writing $e_0=\|(A_0-\tilde X)\Psi\|$ and $e_1=\|(A_1-\tilde Z)\Psi\|$ gives $e_0^2+e_1^2=\sqrt2\,\varepsilon$. The deficit thus measures how far each station observable is from its device counterpart on the state. To pass from this to the anticommutator we add and subtract $\tilde Z$ and $\tilde X$,
\begin{align}
A_0A_1\Psi&=A_0(A_1-\tilde Z)\Psi+\tilde Z(A_0-\tilde X)\Psi+\tilde Z\tilde X\Psi,\nonumber\\
A_1A_0\Psi&=A_1(A_0-\tilde X)\Psi+\tilde X(A_1-\tilde Z)\Psi+\tilde X\tilde Z\Psi .
\label{eq:s13}
\end{align}
Here we used that $\tilde X$ and $\tilde Z$ act on the device and commute with the station observables. When the two lines are added the last terms cancel, because $\tilde X$ and $\tilde Z$ anticommute. The remaining four terms are bounded with the triangle inequality, $\|A_k\|=1$ and $\|\tilde X\|,\|\tilde Z\|\le\sqrt2$, which gives
\begin{align}
\big\|\{A_0,A_1\}\Psi\big\|\le(1+\sqrt2)(e_0+e_1)\le(1+\sqrt2)\big[2(e_0^2+e_1^2)\big]^{1/2},
\end{align}
and with $e_0^2+e_1^2=\sqrt2\,\varepsilon$ we obtain $\|\{A_0,A_1\}\Psi\|\le(1+\sqrt2)2^{3/4}\sqrt\varepsilon=\kappa\sqrt\varepsilon$. Applying this to each pair $a<b$ of station settings, with $\eta_{ab}=\|\{R_a,R_b\}\Psi\|$, completes the proof of Eq.~\eqref{eq:kappa}. Since the bound holds for each pair separately, the root mean square of Appendix~\ref{sm:robustproof} obeys $[\sum_{a<b}\eta_{ab}^2/3]^{1/2}\le\kappa\,\bar\varepsilon^{1/2}$, where $\bar\varepsilon$ is the mean of the three deficits, and this form may be used in Eq.~\eqref{eq:robust}.

\subsection{Devices with memory}

So far the analysis was round by round. Real devices may keep memories and correlate their behavior across rounds, which is exactly the situation in which independent and identically distributed statistics cannot be assumed. All the bounds above hold for every state the devices prepare, so they hold for each round conditioned on everything that happened before, and the martingale form of Bernstein's inequality \cite{Freedman1975} replaces the assumption of independent rounds. Let $q$ be the probability of a test round and $N$ the number of rounds used for the certificate, so that the record contains about $Nq$ test rounds and $N(1-q)$ shadow rounds.

\begin{theorem}\label{thm:memory}
Let the devices act sequentially with arbitrary memories, with round types and uniform settings drawn independently in every round, and let the joint state of labs $i$ and $j$ over all rounds be separable. Let $W$ be a witness as in Theorem~\ref{thm:robust}, fixed before the $N$ rounds, let $\hat w$ be the sum of its single-round estimates over the shadow rounds divided by $N(1-q)$, and let $\hat\varepsilon_i$ be the analogous estimate of the mean CHSH deficit of lab $i$ from the test rounds. With probability at least $1-\xi_{\rm w}-2\xi_{\rm t}$,
\begin{align}
\hat w\ge-\frac\kappa2\Big[\big(\|\bm a\|+\|C\|\big)\sqrt{\hat\varepsilon_i+t}+\big(\|\bm b\|+\|C\|\big)\sqrt{\hat\varepsilon_j+t}\Big]-t_{\rm w},
\label{eq:memory}
\end{align}
where $t_{\rm w}=[2V_WL_{\rm w}/(N(1-q))]^{1/2}+2R_WL_{\rm w}/(3N(1-q))$ and $t=[48L_{\rm t}/(Nq)]^{1/2}+2(6+2\sqrt2)L_{\rm t}/(3Nq)$, with $L_{\rm w}=\ln(1/\xi_{\rm w})$, $L_{\rm t}=\ln(1/\xi_{\rm t})$, $V_W=\frac19\sum_{x,y}\max_{b,d}w(x,y,b,d)^2$ and $R_W$ the range of the single-round estimates $w(x,y,b,d)$.
\end{theorem}

The proof has three steps. We first bound the expected estimate in every round, then average these bounds over the rounds, and finally show that the observed averages cannot fall far below the expected ones. Let $\mathcal F_{k-1}$ denote the public record before round $k$. The devices act locally and the record consists of classical outcomes of local measurements, so conditioning on $\mathcal F_{k-1}$ maps the separable joint state of labs $i$ and $j$ to a separable state for round $k$. The round type and the settings are drawn independently of this state, so test and shadow rounds see the same conditional state. Theorem~\ref{thm:robust}, with the root mean square form of Eq.~\eqref{eq:kappa}, therefore bounds the conditional expectation $\mu_k$ of the single-round estimate in a shadow round,
\begin{align}
\mu_k\ge-\frac\kappa2\Big[\big(\|\bm a\|+\|C\|\big)\sqrt{\varepsilon_{i,k}}+\big(\|\bm b\|+\|C\|\big)\sqrt{\varepsilon_{j,k}}\Big],
\label{eq:memory2}
\end{align}
where $\varepsilon_{i,k}$ is the mean deficit of lab $i$ in the conditional state of round $k$. The devices may change their behavior from round to round, so the deficits $\varepsilon_{i,k}$ need not be equal. The square root is concave, however, and the average of the bounds is at least the bound evaluated at the average deficit,
\begin{align}
\frac1N\sum_k\mu_k\ge-\frac\kappa2\Big[\big(\|\bm a\|+\|C\|\big)\sqrt{\bar\varepsilon_i}+\big(\|\bm b\|+\|C\|\big)\sqrt{\bar\varepsilon_j}\Big],
\end{align}
with $\bar\varepsilon_i=\frac1N\sum_k\varepsilon_{i,k}$.

It remains to relate these expected values to the record. Let $Y_k$ be the single-round estimate divided by $1-q$ in shadow rounds and zero in test rounds, so that $\mathbb E[Y_k|\mathcal F_{k-1}]=\mu_k$ and $\hat w=\frac1N\sum_kY_k$. The increments $Y_k-\mu_k$ form a martingale difference sequence. They are bounded by $R_W/(1-q)$, and their conditional second moment is at most
\begin{align}
\mathbb E\big[Y_k^2\,\big|\,\mathcal F_{k-1}\big]=\frac{1}{1-q}\,\mathbb E\big[w^2\,\big|\,\mathcal F_{k-1}\big]\le\frac{V_W}{1-q},
\end{align}
whatever the devices do, because the settings are uniform and drawn by the user, while the outcomes enter only through the bound $w^2\le\max_{b,d}w^2$. Freedman's inequality \cite{Freedman1975} then gives $\hat w\ge\frac1N\sum_k\mu_k-t_{\rm w}$ with probability at least $1-\xi_{\rm w}$. The test rounds are treated in the same way. A test round contributes the estimate $6\,c_{ab}(x,y)\,r\,d$ of the mean CHSH value of a lab, which has the second moment $24$, and dividing by $q$ gives increments bounded by $(6+2\sqrt2)/q$ with conditional second moment at most $24/q$. Freedman's inequality then gives $\bar\varepsilon_i\le\hat\varepsilon_i+t$ with probability at least $1-\xi_{\rm t}$, and likewise for lab $j$. The bound on the average of the $\mu_k$ decreases with the deficits, so the three events together give Eq.~\eqref{eq:memory}, which completes the proof.

A value of $\hat w$ below the right-hand side of Eq.~\eqref{eq:memory} therefore certifies entanglement of labs $i$ and $j$ without any assumption on the independence of rounds, and a union bound covers many pairs and labs. The same argument applies to Theorem~\ref{thm:xzS}, because $\delta_i$ is concave in $\varepsilon_i$ and conditioning on public outcomes keeps biseparable states biseparable.

\begin{figure*}[t]
\centering
\includegraphics[width=0.9\textwidth]{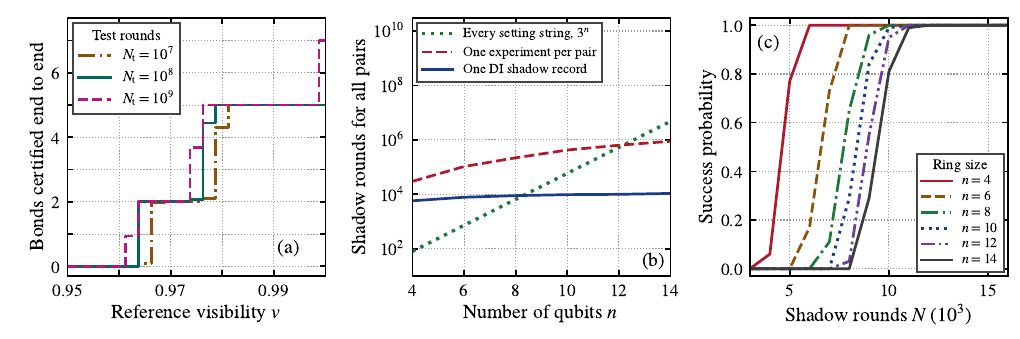}
\caption{\justifying\small Spin-chain simulations. (a) Average number of bonds of the chain of Fig.~\ref{fig:thresholds}(c) certified end to end versus the reference visibility, for $10^7$ (dash-dotted brown), $10^8$ (solid teal) and $10^9$ (dashed magenta) test rounds and $10^6$ shadow rounds, averaged over $100$ simulated experiments. (b) Shadow rounds needed to certify all nearest-neighbor bonds of Heisenberg rings while all pairs are tested, at $99\%$ global confidence and $95\%$ success probability, for one DI shadow record (solid navy) and one dedicated DI experiment per pair (dashed crimson), with the number $3^n$ of setting strings (dotted green). (c) Probability that one record certifies all nearest-neighbor bonds of a ring while all pairs are tested, for $n=4$ (solid crimson), $6$ (dashed brown), $8$ (dash-dotted green), $10$ (dotted navy), $12$ (dash-dot-dotted purple) and $14$ (solid gray), each point averaging $100$ records.}
\label{fig:numerics}
\end{figure*}

\begin{figure*}[t]
\centering
\includegraphics[width=0.9\textwidth]{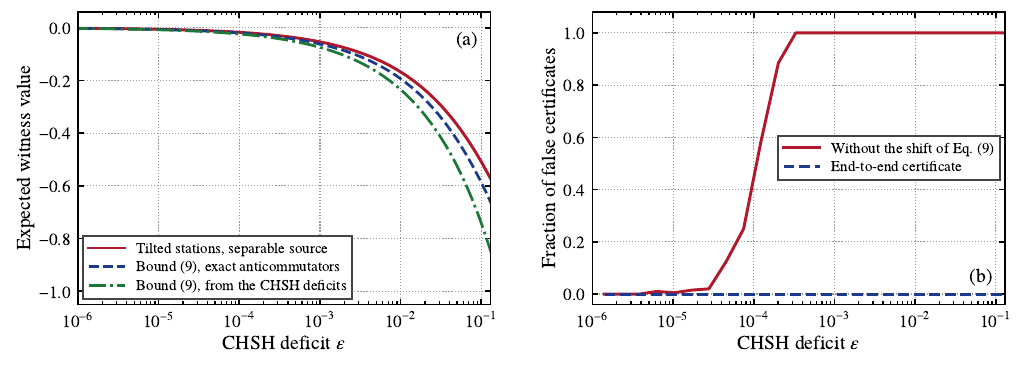}
\caption{\justifying\small Adversarial test of the end-to-end certificate. (a) Expected value of the singlet witness for a separable source teleported into tilted stations (solid crimson), compared with the bound of Eq.~\eqref{eq:robust} evaluated with the exact anticommutators (dashed navy) and with Eq.~\eqref{eq:kappa} from the CHSH deficit $\varepsilon$ (dash-dotted green). (b) Fraction of $200$ simulated experiments in which the witness is falsely certified, without the shift of Eq.~\eqref{eq:robust} (solid crimson) and with the end-to-end certificate of Theorem~\ref{thm:memory} (dashed navy).}
\label{fig:adversary}
\end{figure*}

\section{Numerical methods}\label{sm:numerics}

This appendix describes how the record is simulated, how pairs are certified from finite data, and how the comparison with dedicated pairwise experiments and the adversarial test were carried out. The code for every simulation is contained in the notebook of Ref.~\cite{Code}.

\emph{Simulation.} With honest devices, references of visibility $v$ and white noise $p$ on the source, Theorem~\ref{thm:reduction} gives $\rho_\eff=\mathcal D_v^{\otimes n}\big((1-p)\ket{\psi}\bra{\psi}+p\,\id/2^n\big)$, where $\mathcal D_v$ is the qubit depolarizing channel of visibility $v$. Each round is sampled by drawing uniform settings, rotating the ground state $\ket\psi$ into the chosen local bases, sampling a bit string and flipping each bit with probability $(1-v)/2$, or, with probability $p$, by drawing a uniformly random bit string. We verified Theorem~\ref{thm:reduction} by exact computation with random four-outcome measurements in place of the Bell state measurements and random flag weights, where the estimator reproduces Eq.~\eqref{eq:rhoeff} to machine precision. Lemma~\ref{lem:ball} and Eq.~\eqref{eq:kappa} were checked on several thousand random and nearly optimal instances.

\emph{Certification.} A record of $N$ rounds is split into two halves. The first half gives estimates of all two-body marginals. For each pair we take the eigenvector $\ket\phi$ of the smallest eigenvalue of the estimated partial transpose and define $W_{ij}=(\ket\phi\bra\phi)^{T_j}$, which satisfies $\tr(W_{ij}\tau)\ge0$ for every separable $\tau$ \cite{Guhne2009}. The second half provides $N/2$ independent values of $\tr(W_{ij}\hat\rho)$ in $[-9,9]$, and the empirical Bernstein inequality \cite{Maurer2009} gives the upper confidence bound
\begin{align}
\bar w+\sqrt{\frac{2V\ln(2m/\xi)}{N/2}}+\frac{7R\ln(2m/\xi)}{3(N/2-1)},
\label{eq:s8}
\end{align}
with sample mean $\bar w$, sample variance $V$, range $R=18$, $m=n(n-1)/2$ tested pairs and $\xi=0.01$. A pair is certified assuming exact station observables when this bound is negative, and end to end when it stays negative after adding the shift of Eq.~\eqref{eq:robust} evaluated with Eqs.~\eqref{eq:kappa} and \eqref{eq:s5}. For Fig.~\ref{fig:numerics}(a) we simulate complete experiments. The counts of each test-round setting and outcome are drawn from the multinomial distribution of honest references with visibility $v$, which gives $\hat\varepsilon_{ab}$ and, through Eqs.~\eqref{eq:s5} and \eqref{eq:kappa}, the values $\eta_i$. For each bond the shadow counts of the two halves of the record are drawn from the exact distribution of the corresponding marginal of $\rho_\eff$, independently for different bonds. This is legitimate because the union bound holds for arbitrarily correlated estimates, the witness $W_{ij}$ is learned from the first half and the bound \eqref{eq:s8} is evaluated on the second, together with the shift of Eq.~\eqref{eq:robust}. The total confidence is $98\%$, and every point averages $100$ runs.

\emph{Memory-robust certification.} Applying Theorem~\ref{thm:memory} to the record of Fig.~\ref{fig:thresholds}(c), with $L_{\rm w}=\ln(m/\xi)$ and $L_{\rm t}=\ln(n/\xi_{\rm t})$ for the union bounds, $\xi=\xi_{\rm t}=0.01$, and the deterministic second moments $V_W$, which lie between $2.1$ and $3.4$ for the selected witnesses, certifies eight bonds assuming exact station observables and the same five bonds end to end as the bounds for independent rounds \cite{Code}.

\emph{Pairwise tests.} For Fig.~\ref{fig:numerics}(b) the dedicated test of one pair uses shadows of that pair only, with the same witness construction and the confidence level $1-\xi/m$, so that all pairs are covered at the same global confidence. We record the smallest number of rounds $N_2$ with success probability at least $95\%$ in $100$ repetitions and report $mN_2$. For one DI shadow record we sample complete records of all $n$ qubits, so that the correlations between the estimates of different pairs are included, and report the smallest $N$ at which all nearest-neighbor bonds are certified with probability at least $95\%$ in $100$ repetitions, see Fig.~\ref{fig:numerics}(c). Both numbers are read off by linear interpolation of the estimated success probabilities.

\emph{Thresholds.} For $\rho_p=p\ket{\rm GHZ}\bra{\rm GHZ}+(1-p)\id/2^n$ the fidelity is $p+(1-p)2^{-n}$, which exceeds $1/2$ for $p>(2^{n-1}-1)/(2^n-1)$. The stabilizer witness $3\id-2[(\id+X^{\otimes n})/2+\prod_{k=2}^n(\id+Z_1Z_k)/2]$ \cite{Toth2005} equals $2\id-X^{\otimes n}-2^{2-n}\sum_{|S|\,{\rm even}}Z_S$ and has the expectation $2-3p-(1-p)2^{2-n}$, which is negative for $p>(2-2^{2-n})/(3-2^{2-n})$. The partial transpose across one qubit has the smallest eigenvalue $(1-p)2^{-n}-p/2$, which is negative for $p>1/(1+2^{n-1})$. For the curves based on Bell inequalities, GHZ correlations reach the maximal value of the Mermin-type expressions, whose LHV bound gives the visibility $2^{-(n-1)/2}$ for entanglement, while the bound for biseparable quantum models gives $1/\sqrt2$ for GME \cite{Mermin1990,Svetlichny1987,Bancal2011}.

\emph{Adversarial test.} To test the end-to-end certificate against an adversary, we let a separable source send the product of the pure states with Bloch vectors $\pm(1,0,1)/\sqrt2$ to two labs whose stations measure the tilted observables of Appendix~\ref{sm:robustproof}, with $Y$ untouched. The expected value of the singlet witness $\id+XX+YY+ZZ$ is then $-\sin\theta$, and the only nonzero CHSH deficit is $\varepsilon=2\sqrt2[1-\cos(\theta/2)]$, so the mean deficit is $\varepsilon/3$. For each tilt we simulate $200$ experiments with $10^6$ shadow rounds and $10^8$ test rounds and apply the certificate of Theorem~\ref{thm:memory} with $\xi=0.01$. Without the shift of Eq.~\eqref{eq:robust} the witness is falsely certified in most runs once $\varepsilon$ exceeds about $10^{-4}$, whereas the end-to-end certificate never fires, see Fig.~\ref{fig:adversary} \cite{Code}. The bound with the exact anticommutators, $-2\sin\theta/\sqrt3$, lies within a factor $2/\sqrt3\approx1.15$ of the attack.

\FloatBarrier
\bibliography{refs}

\end{document}